\documentclass[%
aip,
jcp,
10pt,
amsmath,
amssymb,
nofootinbib
]{revtex4-2}

\usepackage{titlesec}
\titlespacing*{\section}
{0pt}{1.5ex}{1.5ex}
\titlespacing*{\subsection}
{0pt}{1ex}{1ex}
\titlespacing*{\subsubsection}
{0pt}{1ex}{1ex}
\usepackage{setspace}
\usepackage{tabularx}
\usepackage{wasysym}

\usepackage[version=3]{mhchem} 
\usepackage[dvipsnames]{xcolor}
\usepackage{amsfonts}

\usepackage{graphicx}
\usepackage[colorlinks=true,citecolor=red]{hyperref}

\usepackage[dvipsnames]{xcolor}
\usepackage{url}
\usepackage{color}
\usepackage{dcolumn}
\usepackage{bm}
\usepackage[mathlines]{lineno}
\usepackage{comment}
\usepackage[version=3]{mhchem}

\usepackage[capitalise]{cleveref} 

\usepackage{graphicx} 
\usepackage{amsmath}
\usepackage{longtable}
\usepackage{wrapfig,floatflt}
\usepackage{etoolbox}
\usepackage{times}
\usepackage{siunitx}

\usepackage{multirow}
\renewcommand{\bm}[1]{\mathbf{#1}}
\newcommand*{\myfont}{\fontfamily{phv}\selectfont}
\DeclareTextFontCommand{\textmyfont}{\myfont}

\newcommand{\angstrom}{\textup{\AA}}

\let\oldbibliography\thebibliography
\renewcommand{\thebibliography}[1]{\oldbibliography{#1}
\setlength{\itemsep}{0pt}} 
\allowdisplaybreaks

\makeatletter
\renewcommand{\thesection}{\arabic{section}}
\renewcommand{\thesubsection}{\arabic{section}.\arabic{subsection}}
\renewcommand{\p@subsection}{}

\renewcommand{\p@subsubsection}{}
\makeatother

\begin{document}


\title{Water-Oxide Interfaces: The Role of Surface Chemistry, pH Environments and Density Functionals from \emph{Ab initio} Molecular Dynamics}

\author{Jack Yang}
\affiliation{School of Materials Science and Engineering, University of New South Wales, Kensington, New South Wales 2052, Australia}
\email{jianliang.yang1@unsw.edu.au}

\date{\today}

\begin{abstract}
Water-oxide interfaces are central to a wide range of physicochemical processes, including heterogeneous catalysis, electrochemistry, and corrosion. Computational modellings plays a critical role in understanding the atomistic mechanisms of these processes, particularly in light of recent advances in machine-learned interatomic potentials and atomistic foundation models. However, most existing foundation models focus predominantly on bulk inorganic materials, molecular systems, and solid surfaces \emph{in vacuo}. Because water-oxide interfaces lie at the intersection of quantum chemistry and condensed matter physics, their complexity has left them underrepresented in existing training sets. Here, we present the initial release of a consistently curated \emph{ab initio} molecular dynamics database of water-oxide interfaces. It encompasses diverse oxide chemistries, aqueous environments, and two exchange-correlation approximations. We combine the database with unsupervised machine-learning approaches to systematically identify how these factors jointly affect interfacial water structure. Continued expansion of the database will help bridge the configurational and chemical gaps between existing inorganic and molecular datasets, supporting the development of foundation models for materials chemistry.
\end{abstract}	
\maketitle

\section{Introduction}

The energetics, structures and dynamics of water on the oxide surfaces play an important role in heterogeneous catalysis, electrochemistry, corrosion, and semiconductor processing technologies.\cite{Hussain2017,Mu2017,Banuelos2023,DorMohammadi2018,Chen2023} There exist now  ample evidences on the ubiquity of water involved in these physiochemical processes, in which it does not merely act as the solvent, but also as an active participant in these processes that occur on the water-oxide interfaces, by facilitating both the charge and mass transfers, thus fundamentally changing the energetic landscapes of these processes. This is often mediated cooperatively\cite{Mahadevi2016} by the hydrogen bonding networks formed amongst the water molecules,\cite{Li2020} rendering the treatment of water as solvents explicitly in atomistic modelling critically needed to better understand these processes.

For instance, \citet{ma2022} demonstrated that the photocatalytic reactions on \ce{TiO2} surface is facilitated by the immediate surface water layer through the coupled proton and hole transfers,\cite{HammesSchiffer2010}  and \citet{Zhuang2025} studied the water splitting reactions on the \ce{BaVO4} surface, demonstrating that the proton transfer occurs first and determines the reaction barrier, whereas the electron transfer proceeds  afterwards without an energy barrier. These chemical reactions that occur at the boundaries between a molecular system (water) and condensed matter system (oxide) manifest a complex physical entity in which localised and periodic electronic states of matters mutually interact and determines the total system behaviour cooperatively. An example can be seen  by \citet{Hong2017}, who performed a systematic study on the OER (oxygen evolution reaction) on 13 different ABO$_3$-type perovskites, and reveals how the solid-state charge transfer energies are interplaying with the proton transfer energies to change the reaction from a proton-transfer-limited to an electron-transfer-limited one.

In this regard, being able to obtain an atomistic level understanding of the interaction between water and the oxide surfaces is critical to guide the processes of materials designs and optimisations, this will help us to rationalise how the behaviours of water on surfaces depend on the interplay amongst multiple factors, such as the crystallographic facets, surface structures and defects, water adsorptions and dissociations, formations of the surface hydroxyls, as well as the aqueous environments. 

The importance of crystal facet engineering can be corroborated by a multitude of recent investigations. \citet{Lahiri2023} studied the facet-dependent water dissociation behaviours on the $\alpha$-ferrite surfaces, and demonstrated that the high-index $(104)$ surface are more prone to the formations of oxygen vacancies, which promotes the dissociations of water to form surface hydroxyls. \citet{kang2021facet} showed that molecular adsorption of water is preferred on the $\{101\}$ facets of \ce{TiO2}, whereas chemisorption is preferred on the $\{001\}$ and $\{100\}$ facets. \citet{rao2018surface} combined experimental and theoretical investigations to examine the water dissociation behaviours on the rutile \ce{RuO2} surfaces and found that water dissociation is maximum on the $(101)$ surface, followed by $(110)$, $(001)$ and $(100)$ surfaces. In particular, the electrostatic potentials of oxide surfaces play the important roles on the preferences of the water adsorption states, which was demonstrated in an earlier theoretical study on the \ce{Co3O4} $(110)$ surface.\cite{chen2012water} Lastly, \citet{kerisit2011water} studied the water structures on the haematite surfaces with three crystallographic orientations $(001)$, $(012)$ and $(110)$, and demonstrated that the statistical distributions of the oxo ($\equiv$\ce{Fe3O}), hydroxo ($\equiv$\ce{Fe2OH}) and aquo ($\equiv$\ce{FeOH2}) groups are strongly dependent upon the orientations of the crystal facets. From a machine-learning perspective,\cite{musil2021physics} these facet-dependent behaviours can be considered as examples where the short-ranged local surface coordination environments strongly dictates how surface atoms interacts with the water molecules.

Another crucial factor that can affect the collective behaviours of water on surfaces, which is difficult to be accounted for in the conventional surface simulations performed \emph{in vacco}, is the pH of the aqueous environments.\cite{sakong2018electric} For examples, \citet{Wei2023} applied heterodyne-detected vibration sum frequency generation spectroscopy to determine the water structures on \ce{SiO2} surface over a pH range of 2-12. Under the acidic condition (pH 2-6), a high abundance of protonated silanol group (SiOH) was observed. Consequently, the interfacial water prefers an H-down orientation with its OH groups directed away from the surface. In the neutral environment (pH 6-7.5), the water layer undergoes collective rearrangements, whereby the Stern layer exhibits the weakest orientational ordering. Under the alkaline condition (pH 7.5-12), the asymmetric hydrogen bonding of the interfacial water molecules is facilitated by the negatively charged \ce{SiO-} silanolate group, such that one of the OH group in the water molecule prefer pointing down to the surface to form hydrogen bond, with the other OH group pointing up. It also suggests that, under their experimental setup, water dissociation under alkaline condition was not observed. \citet{Adhikari2025} examined pH-dependent water activities on \ce{MgO} $(001)$ and $(111)$ surfaces with the vibrational sum frequency generation spectroscopy, from which both surfaces show point-of-zero-charge at around pH of 12. Under the acidic environment, the number of molecularly adsorbed water decreases with decreasing pH. Within the pH region of 7-10, no significant change in the surface hydroxyls with respect to pH was observed experimentally. It was also found that, under the alkaline environment, the \ce{MgO} surface becomes negatively charged such that the positive water dipole prefer pointing down towards the surface. Finally, \citet{Neumann2026} combined experimental and computational approaches to study water on \ce{Al2O3} $(012)$ surface  over the pH range of 3-12. The study revealed two distinct adsorbed water layers at the water-oxide interface, which shifts towards the substrate near the transition pH of 6.5 and 10.6 in response to the deprotonation of the aluminol groups. Nevertheless, interpreting the spectroscopic signals often requires some fitting processes based on some underlying assumptions, thus the atomistic structural information of the water layers are inferred rather than directly observed.

Atomistic modellings, particularly when combined with statistical sampling under an appropriate thermodynamic ensemble, can provide us with detailed structures, energetics and dynamics of water-oxide interfacial systems with predictive accuracies. When the simulations are carefully designed, it offers us a unique route to examine how different chemical, structural and environmental factors act, either individually or collectively to determine the behaviours of water on inorganic surfaces. Nevertheless, systems like water-oxide interfaces are intrinsically challenging to simulate, often requires us to perform \emph{ab initio} molecular dynamics (AIMD) with semilocal density functional theory (DFT) to achieve a reasonable descriptions of the systems' energetics. 

These challenges arise from a multitude of interdependent factors, including: (a) The coexistences of a diverse range of chemical interactions that encompass covalent, ionic, hydrogen bonding and its associated nuclear quantum effects,\cite{Ceriotti2016} as well as  dispersion interactions in a single system, have been long recognised as challenging in achieving a balanced and accurate theoretical treatments for these systems.\cite{Carrasco2012} On the dispersion interactions itself, the highly successful -D3\cite{Grimme2010} correction scheme for DFT in the paradigm of molecular quantum chemistry is known to have its own shortfall when comes ionic surfaces.\cite{gould2016fractionally} (b) The local chemical environments\cite{Bartok2013} are highly diverse and dynamics, which includes the reconstructions of oxide surfaces, reactions between the water molecules and the non-passivated surface sites, and the structural rearrangements of the interfacial water, which alll comes outside the typical parameterisation ranges of classical atom-atom forcefields.\cite{Harrison2018} Many of these processes come conjunctively with electron transfers,\cite{HammesSchiffer2010} rendering their treatments with electronic structure theory approaches. (c) Whilst AIMD provides a principled way to predict the interfacial water behaviours from solving the physical equations governing the interactions and dynamics of materials at the atomistic scale, their $\sim\mathcal{O}(N^3)$ scaling makes statistical samplings that reach the desirable length and time scales highly computational demanding, and is only become increasingly more feasible with GPU-accelerated periodic DFT codes.
  
The recent advancements in the machine-learning interatomic potentials (MLIP),\cite{Unke2021} particularly the emergence of the MACE (many-body atomic cluster expansion)\cite{batatia2022mace}-based foundational models\cite{batatia2023foundation} for materials trained on DFT materials databases,\cite{Jain2013,Deng2023,BarrosLuque2026} have offered the opportunities to transit from system-specific MLIP to general-purposed energy models for atomistic materials simulations, enabling long-time and large-scale MD samplings of materials systems to be achieved at costs similar to traditional forcefield with an accuracy in par with modern DFT, without explicitly solving the electronic self-consistent-field problem, but solely based on the local atomic environments.\cite{Bartok2013} However, these foundation models are trained on datasets with a well-defined scope, such as for bulk inorganic solids,\cite{Jain2013,BarrosLuque2026} molecules,\cite{Ramakrishnan2014} or surface-adsorbant interactions \emph{in vacco},\cite{Chanussot2021}  making systems such as water-oxide interfaces under explicit solvents generally outside the scope of the databases on which these MLIPs are trained. We note that, with sufficient training data, foundational models are capable of extrapolating to new materials systems that are outside the training set.\cite{batatia2023foundation} However, given that most of these databases are collated at the PBE\cite{perdew1996generalized} level of theory, which are known to overly order the bulk water structure,\cite{gillan2016perspective,Chen2017} a problem that can be mitigated with meta-GGA functionals, such as SCAN,\cite{Sun2015} it imposes a critical need to generate more accurate training data for foundational model fine-tuning, specifically for interfacial water systems.

\begin{figure}[h]
    \centering
    \includegraphics[width=0.7\linewidth]{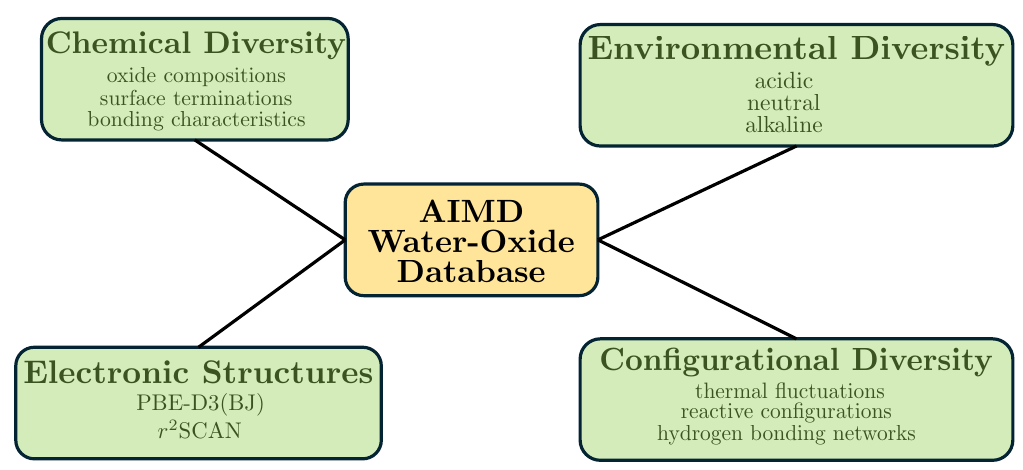}
    \caption{\textbf{Design scope of the current water-oxide database.} The water-oxide database curated in this study is designed to cover a wide range of structural, environmental and configurational diversities, which are investigated with two different density functional approximations, allowing us to gain a deeper understanding on how the water-oxide interfacial structures and dynamics are collectively affected by these factors.}
    \label{fig:database_scope}
\end{figure}

In recognition of the scientific significance and the existing research gap, the current work presents a systematically and consistently collated AIMD database for water-oxide interfacial systems under explicit solvents (\cref{fig:database_scope}). Statistical samplings are performed across a range of oxide chemistries, each under three different aqueous environments, namely acidic, neutral and alkaline conditions through changing the number of hydrogen atoms in the system while constraining the total number of electrons. For each oxide/aqueous environment combinations, AIMD were performed independently with a GGA and meta-GGA functional to examine how the interfacial water structures are dependent upon the density functionals.  With such an approach, the thermal equilibration stage of AIMD will drive the system to the thermodynamically most probable interfacial states according to the fundamental physics that govern the atom-atom interactions and the system dynamics. Most importantly, in order to attain a visually appealing way to understand how different aqueous environments and the choice of density functionals collectively affect the interfacial water structures, we extended the previously proposed unsupervised learning approach\cite{gasparotto2014recognizing,zeng2023mechanistic} that enables us to unpick how the probability densities of different hydrogen structural motifs varies under different sampling conditions. The current manuscript reports the initial release of our water-oxide AIMD database, spanning across 4 oxide systems, 5 different surface terminations and 38 independent AIMD trajectories  (or $\sim$2.5 million MD frames) in total, the content of which are  to be expanded continuously to advance the research in this area.

\section{Computational Methodologies}
\label{sec:methodology}

\subsection{Structural Models}

\begin{figure*}[htb]
    \centering
    \includegraphics[width=\textwidth]{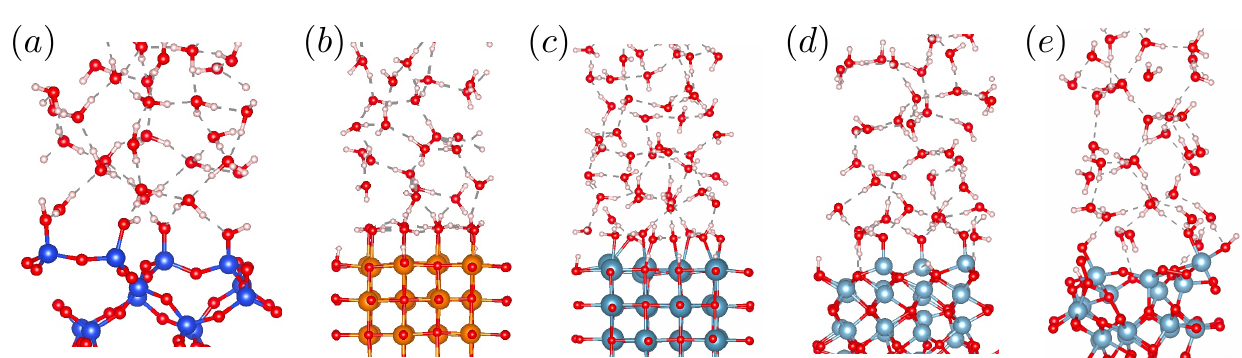}
    \caption{\textbf{Representative MD snapshots of water-oxide interfacial structures.} (a) \ce{SiO2} (001), (b) \ce{MgO} (001), (c) \ce{CaO} (001), (d) \ce{Al2O3} (0001) with Al termination and (e) \ce{Al2O3} (0001) with O termination.}
    \label{fig:systems_figure}
\end{figure*}

To construct the solvated models of the oxide surfaces, we extracted the bulk crystal structure from the Materials Project database\cite{jain2013commentary} without further geometry optimisation, and the lattice parameters of the bulk crystal structures are kept fixed in all subsequent calculations. The atomistic models of the nominated surfaces were constructed by cleaving a $(2\times2\times2)$ supercell of the bulk crystal structures along the Miller indices of interest using the Atomic Simulation Environment (ASE) Python package.\cite{larsen2017atomic} A vaccum layer of 21 \angstrom\ was first added along the surface normal, which created an empty region in which explicit water molecules was filled using the \texttt{Packmol} package,\cite{martinez2009packmol}, after which, another vaccum layer of the same thickness was add to the top of the explicit water layer to prevent the interaction between the periodic images. The room-temperature density of water (1 g/cm$^3$) was chosen for determining the number of water molecules to be added into the simulation box. The acidic (alkaline) aqueous environment was modelled by randomly adding (removing) a hydrogen atom from the water layer, while keeping the total number of electrons the same as for the neutral case. All oxide surfaces that have been investigated in the present work are listed in \cref{tab:compound_table}, with a representative atomistic structure taken from AMID snapshot shown in \cref{fig:systems_figure}.

\begin{table}[tbh]
\caption{List of oxide surfaces that are investigated in this work.}
\label{tab:compound_table}
\centering
\small 
\begin{tabular}{p{3cm}p{3cm}p{10cm}}
\hline\hline
\textbf{Mater. Proj.\cite{jain2013commentary} Entry} & \textbf{Oxide Surfaces}  & \textbf{Remarks} \\
\hline
\texttt{mp-554089} & \ce{SiO2} $(001)$ & Oxide with weak reduction power. One of the most extensively studied surfaces due to its critical role in modern semiconductor technologies.\\
\texttt{mp-1265} & \ce{MgO} $(001)$ & Alkaline earth oxide. A representative material with a simple rock-salt structures, which is ideal for benchmarking purposes.\\ \texttt{mp-2605} &\ce{CaO} $(001)$ & Similar chemistry as \ce{MgO} with larger cation radius, enabling the investigation the relationship between cation radius and tendency of surface hydroxylation.\\
\texttt{mp-1143} &  $\alpha$-\ce{Al2O3} $(0001)$ & An exemplary amphoteric oxide. System with strong surface dipole moments that can interact strongly with \ce{H2O}. Surfaces with both Al- and O- terminations are investigated separately. \\
\hline\hline
\end{tabular}
\end{table}

\subsection{\textit{Ab initio} Molecular Dynamics}
We used the Vienna \textit{Ab initio} Simulation Package (VASP) to perform the AIMD simulations, \cite{kresse1996efficient} with the standard projector augmented wave (PAW) method.\cite{kresse1999ultrasoft} For each system (defined as the oxide surface together with the choice of neutral/acidic/alkaline water later), MD samplings were performed using two different exchange-correlation (xc) functionals, namely, the PBE\cite{perdew1996generalized} augmented with the Becke-Johnson damped  Grimme's -D3 dispersion correction [PBE-D3(BJ)],\cite{Grimme2010_D3,Grimme2011_D3BJ} and the hybrid r$^2$SCAN\cite{Furness2020_r2SCAN} functional without \emph{ad hoc} dispersion corrections. The planewave cutoff energy was set to 400 eV for all calculations, and a single $\Gamma$-point was used for sampling the Brillouin zone to speed up the calculations. All AIMD simulations were performed without explicit inclusion of spin polarisation unless specified otherwise, and at a time step of 1 fs. Each system was first equilibrated from 10 to 310 K over a period of 15 ps using the velocity scaling algorithm. Subsequent production runs were performed in the \textit{NVT} ensemble at 310 K for 50 ps using the Andersen thermostat\cite{andersen1980molecular} with a very small collision probability of 0.01 to ensure that the dynamics of the system is not significantly perturbed by the thermostat.

\subsection{Machine Learning Analysis of the Hydrogen Environments} To facilitate the analysis of the AIMD trajectories, we follow the procedures described in the recent work of \citet{zeng2023mechanistic} that applied unsupervised machine learning approach to analyse the hydrogen environments\cite{gasparotto2014recognizing} in water molecules at the water/oxide interfaces. In brief, the local chemical environment around each hydrogen atom is described by a feature vector $\bm{\mathcal{X}}$ that includes the information such as the distances and angles to its neighbouring atoms. Using the computed features themselves allows us to directly classify the types of hydrogen/water environments on the oxide-water interfaces, including: (1) \ce{H2O}$^{(>1)}$, which are \ce{H2O} far from the surface, (2) H-O$_{t}$, which denotes the hydrogen atom that is attached to the surface oxygen, (3) HO-M, which denotes surface hydroxyl group that is bonded to the surface metal cation, (4) \ce{H2O}-M, which is the water molecule that is coordinated to the surface metal cation, and finally, (5)  \ce{H2O}$^{(1)}$, which is the first layer of water molecules that are not directly bonded to the surface.

This gives a large number of features for all hydrogen environments that have been sampled in the AIMD trajectories. For example, for the water-\ce{MgO} system under the neutral conditions, a total number of 2.35$\times10^{5}$ feature vectors are computed for MD frames extracted every 20 fs gap. To reduce the computational cost, a sparsified version of kernel principal component analysis (KPCA) is applied to produce a low-dimensional map of the hydrogen environments using the \texttt{scikit-learn}\cite{scikit-learn} python package. The process starts from using furthest-point-sampling to select a subset of 2000 feature vectors to generate the first two principal components $(\bm{v}_1,\bm{v}_2)$ using the cosine similarity kernel. Then a two-dimensional KPCA map is produced by projecting all the feature vectors onto $(\bm{v}_1,\bm{v}_2)$. 

To better reveal how the changes in the functionals and the aqueous environments affect the hydrogen environments, we further construct the KPCA-diff maps that show the regions in the KPCA map where the hydrogen environments have higher probabilities of occurrence when sampled under one condition (e.g., with r$^2$SCAN) compared to another condition (e.g., with PBE, which will be denoted as the base in the subsequent discussion). It is apparent that we cannot directly substract KPCA maps that are independently generated from two sets of different data. To solve this problem, we first generate the KPCA map with the base data, which we will denote the projected data as $\{\bm{x}^{\mathrm{base}}\}$ with the corresponding principal components $(\bm{v}_1^{\mathrm{base}},\bm{v}_2^{\mathrm{base}})$. Then we project the other set of data onto the same principal components $(\bm{v}_1^{\mathrm{base}},\bm{v}_2^{\mathrm{base}})$ to obtain the corresponding projected data $\{\bm{x}\}$. Subsequently, we applied kernel density estimation (KDE) to compute the probability density of the projected data $\{\bm{x}\}$ and $\{\bm{x}^{\mathrm{base}}\}$, which we will denote as $p(\bm{x})$ and $p^{\mathrm{base}}(\bm{x})$, respectively. Finally, the KPCA-diff map is generated with an underlying KPCA map for $\{\bm{x}^{\mathrm{base}}\}$ with regions highlighted where $p(\bm{x})$ is higher than $p^{\mathrm{base}}(\bm{x})$. Effectively, the KPCA-diff map provides a way to visualise which part of the hydrogen environments are more likely to be sampled under one condition compared to another condition, and thus can provide insights into how the changes in the functionals and the aqueous environments affect the hydrogen environments of water molecules at the oxide-water interfaces.\footnote{Because the furthest-points sampling employed in the sparsified KPCA analysis is stochastic in nature, every time multiple KPCA-diff maps are generated to compare AIMD trajectories with respect to a given reference KPCA map, the reference kernel principal components are stored and kept in memory and remain unaltered when the series of KPCA-diff maps are generated. As such, when KPCA-diff maps are presented, the corresponding reference map are also presented along. In general, the qualitative differences among the maps generated for the same trajectories across multiple stochastic KPCA runs are small, and will not fundamentally change the findings presented here.}


\subsection{Hydrogen Bond Occupancy and Lifetime Analysis}
\label{sec:h_bond_dynamic_method}

AIMD samplings play a critical role in facilitating us to understand the dynamic behaviours of materials at the atomistic scale, and for the current investigations on the water-oxide interfacial systems, our primary focus will be on how the dynamics of water-water (WW) and water-oxide (WO) hydrogen bonds are affected by the chemistries of the oxide surfaces, as well as the theoretical treatments of the electronic quantum effects in the AIMD samplings. Here, the dynamics of the hydrogen bonds shall be characterised with two indicators: 

(a) The \emph{edge occupancy}, in which giving a total of $N$ MD frames,  is defined as $p_i=\frac{1}{N}\sum_{t=1}^{N}\ell_i(t)$, where $\ell_{i}(t)=1$ if a hydrogen bond (or an edge $i$) exists between a prescribed donor-acceptor pair and $\ell_{i}(t)=0$ otherwise at a given time $t$. In our simulated system where the maximum number of donor-acceptor pairs is fixed, the shape (skewness) of the statistical distribution $\{p_i\}$ can be further characterised by its arithmetic mean and median. 

(b) The \emph{continuous hydrogen bond lifetime} $\tau_i$ for a given edge, is the number of continuous frames, that begins at the first frame in a consecutive run where a particular edge $i$ is presents, and ends at the last frame before the first subsequent frame where this particular edge is absent. The shape of the statistical distribution $\{\boldsymbol{\tau}_i\}$ is determined on all the lifetime information aggregated across two level. Firstly, for a given edge $i$, there may exist multiple $n_i$ continuous frame segments that are  separated from each other across all $N$ MD frames. In such case,  $\tau_i$ for each continuous frame segment is treated independently and collected together as  $\boldsymbol{\tau}_i=\{\tau_i\}_1^{n_i}$. Then $\boldsymbol{\tau}_i$ for all edges in the systems are collected into one flattened list  $\{\boldsymbol{\tau}_i\}$, from which the skewness of the distribution of the hydrogen-bond lifetimes is determined.

Collecting these statistical information relies on identifying the donor-acceptor pairs and correctly assigning the connecting hydrogen bond for each pair, in every frame across the entire AIMD trajectory. This procedure is detailed as following.

\subsubsection{Determination of the Identities of Oxygens}

Each oxygen atom need to be assigned as  belonging to  either the water molecule or the oxide surface in order for us to differentiate the dynamics of WW and WO hydrogen bonds. To ease such a differentiation, we use the first ten AIMD frames from the equilibration run, in which the water and oxide layers still remain relatively well separated from each other. For each oxygen atom, the workflow computes the mean oxygen-hydrogen and oxygen-oxide-cation coordination over these reference frames based on the pairwise atom-atom Cartesian distances taking into account the periodic boundary conditions of the simulation cell. An oxygen is assigned to a water molecule if it had a mean coordination number less than 0.5, otherwise, it is assigned to surface oxide  if its coordination number was at least 0.5 below the bulk cation coordination, or it had a hydrogen neighbour in at least 0.25 of the sampled frames. Remaining oxygens are assigned to the bulk oxide. Once classified, the oxygen identities remain unchanged when analysing the production AIMD trajectories, thus are not dynamically updated. 

In the above analysis, the following neighbouring atom distances were used: 2.15 $\mbox{\AA}$ for Si-O, 2.65 $\mbox{\AA}$ for Mg-O, 3.10 $\mbox{\AA}$ for Ca-O, 2.45 $\mbox{\AA}$ for Al-O and 1.25 $\mbox{\AA}$ for H-O. All hydrogen bond statistics are restricted to water-water and water-surface-oxygen pairs only.

\subsubsection{Determination of Instantaneous Hydrogen Bond}

In each production AIMD frame, every hydrogen is assigned to its nearest oxygen based on the Cartesian distances accounting for the periodic boundary condition. An oxygen atom is classified as bonded to a hydrogen covalently when $d(\mathrm{O}-\mathrm{H})\leq 1.25\mbox{ \AA}$. For every oxygen-oxygen pair in the systems, a \emph{directed} donor (D) $\to$ acceptor (A) link is classified as hydrogen bonded, if there exists at least one hydrogen H has been assigned to D while satisfying all of the following three geometric criteria:
\begin{equation*}
    \begin{cases}
    d(\mathrm{D}-\mathrm{H})\leq 1.25 \mbox{ \AA},\\
    d(\mathrm{D}\cdots\mathrm{A})\leq 3.50 \mbox{ \AA},\\
    \angle \mathrm{D}-\mathrm{H}\cdots\mathrm{A}\geq 150^{\circ},
    \end{cases}
\end{equation*}
in which all distance measures have taken into account the periodic boundary condition. We further restrict the donors to be the water oxygens only, whereas the acceptors can be either the water or the oxide oxygens. In the language of graph theory,\cite{duval2023hitchhiker} an index-ordered (D,A) pair is assigned to be an \emph{edge} if the pair is found to be linked by a hydrogen bond. In the circumstance where the pair is linked by more than one H atoms in a given frame, the edge will only be counted once in the statistical analysis. 

\subsubsection{On the continuity of the AIMD Trajectories}

The entire trajectory is concatenated from multiple short AIMD runs with  automated restarts and continuations executed over many weeks of walltime, which may also been crashed out before finishing the designated number of cycles during the interim because of unforeseen HPC system problems. Hence it is necessary to check for the continuity of the AIMD trajectory, in which the final configuration of one trajectory segment is compared with the initial configuration of the next, and the trajectory is considered as being continuous if the root-mean-squared displacement of all atoms between these two configurations is less than 0.10 $\mbox{\AA}$. An edge is allowed to persist through to the next frame across the segment boundaries if the two segments are found to be continuous, otherwise it will be terminated at the boundary, and re-instantiated at the start of the next segment. This boundary check is recorded as the \texttt{production-file-join} output from the analysis script. Over the entire dataset, which contains 2,145 boundaries, there were only 6 discontinuities identified in 5 different systems, hence we believe that the influence on the collected statistics should be minor.

\section{Results and Discussions}

\subsection{Interfacial Water under the Neutral Condition}

We begin our discussions by analysing the structures of the interfacial water molecules acquired from the AIMD samplings under the neutral aqueous environment. This provides us with the baseline to attain some general insights on the xc-functional-dependency of the water structures on oxide surfaces, as well as the references for the subsequent comparisons of the water structures sampled under the acidic and alkaline conditions.  This will be achieved by focusing on three aspects of water structures: (1) The percentage of surface adsorbed water molecules that are deprotonated (\emph{i.e.} water that has become dissociated upon adsorption on the oxide surface), which is computed by counting the number of HO-M and \ce{H2O}-M environments sampled from the AIMD trajectories [see the details on machine learning in \cref{sec:methodology}], and is defined as:
\begin{equation}
    \label{eq:deprotonation_fraction}
    p_{\mathrm{deprot}} = \left\langle \frac{N_{\mathrm{HO-M}}}{N_{\mathrm{HO-M}}+N_{\mathrm{\ce{H2O}-M}}} \right\rangle_t,
\end{equation}
where the ensemble average $\langle\cdot\rangle_t$ is taken over the the AIMD trajectory. \cref{tab:dissociation_percentage_summary} provides a summary of $p_{\mathrm{deprot.}}$ for all systems investigated in the present investigation.  (2) The layer-resolved density profiles of water molecules [\cref{fig:neutral_environments} (a) and (b)], which are (3) further corroborated by the KPCA maps of the hydrogen environments shown in \cref{fig:neutral_environments} (c) and (d), that provide us with more fine-grained information on the chemical environments around the hydrogen atoms in water molecules at the oxide-water interfaces. 

\begin{table*}[htb]
    \centering
    \caption{Summary of the fractions of water molecules that are found to be deprotonated at the oxide-water interfaces from the AIMD trajectories for different systems simulated with different functionals and aqueous environments.}
    \label{tab:dissociation_percentage_summary}
\small
    \begin{tabular}{lrrrrrrr}
\hline\hline
&  \multicolumn{3}{r}{\textbf{\ce{SiO2} (001)}} & \textbf{\ce{MgO} (001)} & \textbf{\ce{CaO} (001)} & \textbf{\ce{Al2O3} (0001)}  & \textbf{\ce{Al2O3} (0001)} \\ & run \#1 & run \#2
&  run \#3 &  &  &  Al-terminated & \ O-terminated \\
\hline

\textbf{PBE-(D3BJ) Acidic} &   $91.6\%$ & $96.0\%$ & $97.1\%$ & $4.0\%$ & $6.2\%$ & $93.4\%$ & $14.6\%$\\
\textbf{PBE-(D3BJ) Neutral} &  $98.5\%$ & $97.4\%$ & $94.1\%$ & $7.1\%$ & $13.3\%$ & $78.7\%$ & $71.2\%$\\
\textbf{PBE-(D3BJ) Alkaline} & $96.6\%$ & $-$ & $-$ & $3.8\%$ & $20.7\%$ & $89.8\%$ & $95.3\%$\\
\hline
\textbf{r$^2$SCAN Acidic} &   $31.9\%$ & $98.2\%$ & $96.5\%$ & $10.2\%$ & $19.9\%$ & $59.3\%$ & $33.9\%$ \\
\textbf{r$^2$SCAN Neutral} &  $34.3\%$ & $94.8\%$ & $98.8\%$ & $16.3\%$ & $6.4\%$ & $50.7\%$ & $44.1\%$ \\
\textbf{r$^2$SCAN Alkaline} &  $94.5\%$ & $-$ & $-$ & $2.5\%$ & $22.4\%$ & $53.6\%$ & $73.6\%$\\
\hline\hline
    \end{tabular}
\end{table*}

\subsubsection{General Observations on Interfacial Water Deprotonations}

Statistics shown in \cref{tab:dissociation_percentage_summary} revealed substantial differences in the ratios of surface deprotonations across the five binary oxide surfaces investigated. This naturally reflects the general intuition that the nature of the surface chemistry strongly determines the water affinity and tendency to undergo chemisorptions on  surfaces, which is consistent with many prior experimental and theoretical studies on related systems.\cite{de1995atomistic,hasegawa2001selective,kim2002evidence,verdaguer2006molecular,alvim2012density,zhang2023computational} 

Most interestingly, it can be observed from \cref{tab:dissociation_percentage_summary} that $p_{\mathrm{deprot}}$'s on different water/oxide interfaces do not change consistently with respect to the switch of xc-functional with which the AIMD sampling was performed. For example, while  r$^2$SCAN significantly suppressed the water deprotonation on  \ce{Al2O3} (001) regardless of its surface terminations, the effects on the \ce{MgO} and \ce{CaO} (001) are clearly opposite to each other, despite the facts that both  cations (Mg$^{2+}$ and Ca$^{2+}$) belong to the same group in the periodic table, and both surfaces shows significantly lower  $p_{\mathrm{deprot}}$ compare to all other surfaces investigated. Such an observation reflects the complex interplay among statistical fluctuations, fundamental materials chemistries, and the approximations adopted in treating the many-body electronic effects in modern xc-functionals, which we shall briefly discuss some of these aspects here.

Firstly, the surface deprotonation ratio can be correlated with the free energy of surface deprotonation reaction $\Delta G_{\mathrm{deprot}}$ as $p\sim[1+\exp(\beta G)]^{-1}$, where $\beta=1/k_B T$, which shows that, at 310 K, even a small change in the order of $\sim 10-30$ meV in $\Delta G$ due to thermally induced statistical fluctuations can lead to a change in $p_{\mathrm{deprot}}$ by a few fold. Secondly, electronic structure methods are known to be `near-sighted',\cite{Furness2020_r2SCAN,prodan2005nearsightedness} meaning that the (fluctuating) local environments around the water molecules can significantly affects the energies and forces on atoms during AIMD samplings, in particular, meta-GGA functionals such as r$^2$SCAN typically incorporate the kinetic-energy density and additional exact constraints, resulting in their greater sensitivities to the local bonding environments. In addition, how the local chemical environments are accounted in the computations of dispersion interactions are also different between the D3 correction scheme and r$^2$SCAN. This provides a fundamental reason why the chemical nature of the oxide surface is insufficient for predicting the corresponding water deprotonation behaviours on them, as supported by our present comparative study and existing prior investigations. For instance, \citet{dellostritto2019effect} investigated the functional-dependence of hydrogen bonding structures on the \ce{H2O}-\ce{Al2O3} (001) interface, and demonstrated that the formation of surface hydrogen bonding networks is significantly suppressed by the SCAN functional compared to its GGA counterparts. Finally, the different water dissociation behaviours on the \ce{MgO} and \ce{CaO} surfaces demonstrated that the acidity/alkalinity of the metal-oxide bonds near the surfaces also play a significant contribution to the charge transfer behaviours between the surface and the adsorbents, that ultimately determines the tendency of surface water deprotonation, which is also supported by recent theoretical investigation on the thermodynamics of water adsorptions on isostrctural rutile surfaces by \citet{jia2024water}

\subsubsection{Interfacial Water Layering and Structural Ordering}

\begin{figure*}[tbh]
    \centering
    \includegraphics[width=\linewidth]{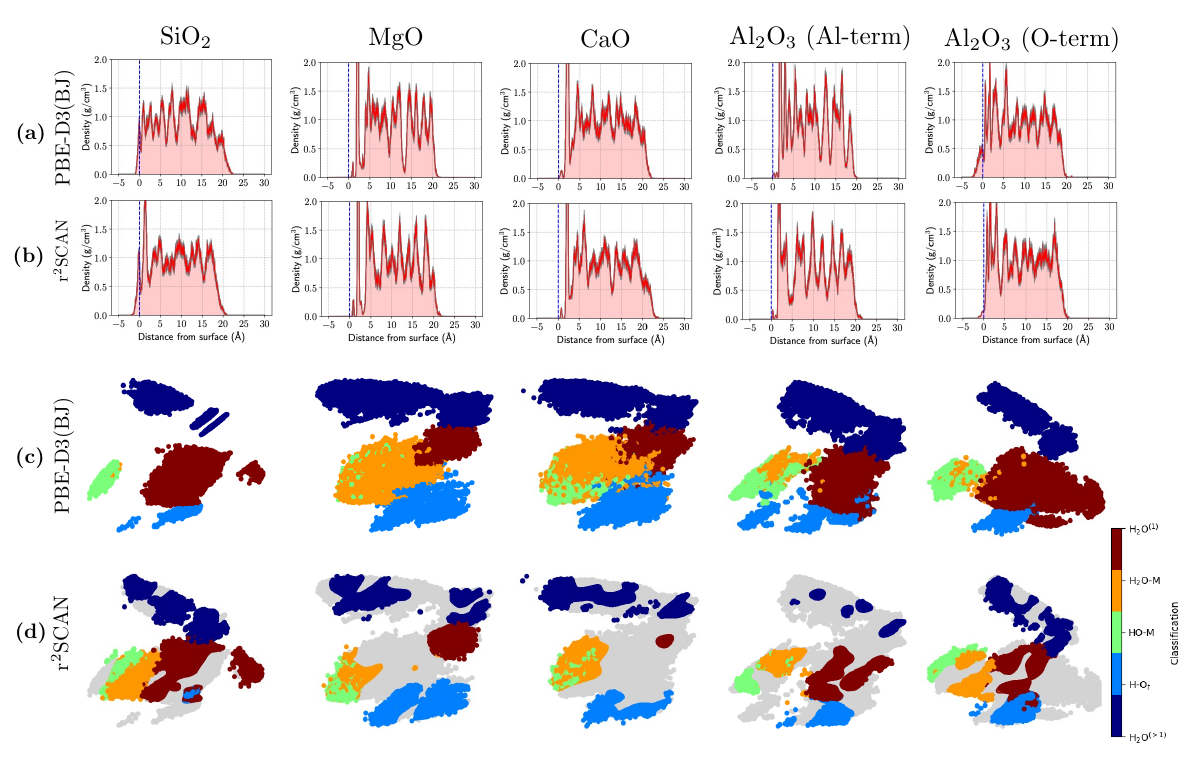}
    \caption{\textbf{Structures of water at the oxide-water interfaces under the neutral aqueous environment.} Rows (a) and (b) show the layer-resolved RDFs of water densities that are computed with PBE-D3(BJ) and r$^2$SCAN, respectively. Blue dashed lines indicates the position of the topmost surface atom, which is set to zero. Row (c) shows the KPCA maps of the hydrogen environments of water molecules as sampled with AIMD at PBE level, with each point colour according to the type of the hydrogen environment. Row (d) shows the KPCA-diff maps, using the principal components retains from (c), highlighting regions of the hydrogen environments that have higher probabilities of occurrence when sampled with r$^2$SCAN, compared to PBE-D3(BJ).}
    \label{fig:neutral_environments}
\end{figure*}

Further insights on how the water molecules are structured near the oxide surface can be obtained by  examining the radial distribution functions (RDF) of the water densities away from the boundary of the oxide surface, which are shown in \cref{fig:neutral_environments}(a-b). In particular,  the density of water in the vicinity of the water-oxide interface (blue dashed lines in the RDF plots) can provide us with more details to interpret the materials and xc-functional dependent surface water deprotonation ratios as presented in \cref{tab:dissociation_percentage_summary}. Focusing first on cases where notable differences in the surface deprotonation ratios are observed, for examples: (a) The higher deprotonation ratio revealed by AIMD with PBE-D3(BJ) on the O-terminated \ce{Al2O3} (001) surface is reflected in the appearance of a shoulder-like decay of RDF way below the surface boundary by $\sim$2.5 $\mbox{\AA}$, whereas the RDF from AIMD sampling with r$^2$SCAN exhibits sharp rise at the surface boundary. (b) For the alkaline-earth-metal oxides MgO and CaO, the RDF computed from both PBE-D3(BJ) and  r$^2$SCAN all show a sharp first peak just above the surface boundary, reflecting the lower deprotonation ratios on these surfaces. Consequently, we also see a strong second peaks in the RDFs next to the first one, when moving further away from the interface. These indicate the distinctive existences of highly ordered water layers at the water-oxide interfaces in both the \ce{H2O}-\ce{MgO} and \ce{H2O}-\ce{CaO} systems, which are absent in the other water-oxide systems investigated here.

A notable feature across the RDFs for all five systems, is that they all show noticeable oscillatory patterns, indicating that the water structures are generally ordered up to $\sim20$ $\mbox{\AA}$ away, particularly on the \ce{MgO} (001) surface, even when the AIMD samplings were performed with the r$^2$SCAN functional, which is expected to be less prone to generate ordered structures for liquid water.\cite{gillan2016perspective} While the small lateral dimension of the simulation supercell and the finite thickness of the explicit water layers may have contributed to this observation, the polar ionic solid surfaces are likely to be playing a significant role in inducing  the  long-ranged corporative ordering of water molecules on these surfaces,\cite{mahadevi2016cooperativity} which itself constitutes an interesting topic for ongoing research.

\subsubsection{Atomistic Environments of Hydrogen as Revealed by KPCA}
\label{sect:KPCA-neutral}

\cref{fig:neutral_environments}(c-d) shows the KPCA(-diff) maps of the hydrogen environments on five different binary oxide surfaces at 310 K, as revealed from AIMD samplings with PBE-D3(BJ) [\cref{fig:neutral_environments}(c)] and r$^{2}$SCAN [\cref{fig:neutral_environments}(d)], which provide us with more detailed view on the diverse atomistic structures and chemical environments around the hydrogen atoms, particularly for those in the direct contact or close to the oxide surfaces. We shall discuss the observations on each water-oxide interface system in details individually, as following.

\begin{enumerate}
    \item \textbf{\ce{SiO2} (001) surface}: The appearance of a sharp second, and also the highest peak in the RDF, that is directly above the interface from the AIMD sampling performed with r$^{2}$SCAN, which is not seen in the corresponding RDF from PBE-AIMD, can be correspondingly reflected in the KPCA-diff map with the unique orange \ce{H2O}-M cluster, which represents water that is molecularly adsorbed onto the surface Si atoms. Consequently, the favour of \ce{H2O}-M states strongly suppressed the existence of \ce{H+} that is dissociated from the water molecule and become chemisorbed onto the surface oxygen in the r$^{2}$SCAN AIMD trajectory, which is reflected in the disappearance of the light-blue clusters at the bottom part of the KPCA-diff map. The r$^{2}$SCAN result also shows significant rearrangement in the water structure that is far away from the water-oxide interface, particularly reflected in the change in the dark blue cluster representing \ce{H2O}$^{(>1)}$. Overall, these changes collectively lead to a more compacted water layer on the  \ce{SiO2} $(001)$ surface from r$^{2}$SCAN AIMD sampling. The changes that are observed in the KPCA-diff map is considered to be the most prominent amongst all five systems that have been investigated, and will be further discussed in \cref{sec:sio2_neutral_bifurcation}.
    \item \textbf{\ce{MgO} (001) surface}: The r$^{2}$SCAN result shows that $p_{\mathrm{deprot}}$ doubled compared to that of  PBE-D3(BJ) (\cref{tab:dissociation_percentage_summary}), this is reflected in the KPCA-diff map through  the noticeable increase in the population of H-O$_{t}$ environments across the whole light-blue-coloured cluster, and correspondingly, an increasing population of the surface hydroxyl HO-M (green) appearing on the bottom left of the KPCA-diff map. 
    \item \textbf{\ce{CaO} (001) surface}: We seen from \cref{tab:dissociation_percentage_summary} that the xc-functional dependence of $p_{\mathrm{deprot}}$ on the CaO surface is essentially reversed compared to that on the MgO surface. Correspondingly, on the KPCA-diff map, one sees that the change in the H-O$_{t}$ environments now occupies a smaller (bottom) portion of the light-blue-coloured cluster, whereas the change in the HO-M environment mainly manifests itself as a redistribution of the green points (HO-M) on the KPCA-diff map with a slightly decreased population. 
    \item \textbf{\ce{Al2O3} (0001) surfaces}: Across both the Al- and O- terminated \ce{Al2O3} (0001) surfaces, a lower $p_{\mathrm{deprot}}$ acquired from AIMD samplings with r$^{2}$SCAN is predominantly reflected through the increased populations of the molecularly adsorbed water (\ce{H2O}-M orange cluster), as demonstrated on the KPCA-diff map.
\end{enumerate}

Overall, the above analyses demonstrate that the proposed unsupervised learning method has demonstrated its effectiveness in helping us to decipher the diverse atomic environments occurring in a complex chemical system, allowing us to gain deeper insights into their structural characters, and most importantly, acquiring useful knowledge on how different sampling conditions (in this case, the application of different xc-functionals), lead to different sets of atomic environments, which are otherwise impossible to attain from simple statistics [\cref{tab:dissociation_percentage_summary} and \cref{fig:neutral_environments}(a-b)]. This enables us to apply the KPCA-diff maps to further reveal how acidic/alkaline environments change the interfacial water behaviours on the oxide surfaces, which shall be discussed in the following sections.
 
\subsubsection{Initial Configuration Dependent Bifurcation of the H$_{2}$O-SiO$_{2}$ (001) Interfacial Structures} \label{sec:sio2_neutral_bifurcation}

The appearance of a large (orange-coloured) cluster in the KPCA-diff map that corresponds to the molecularly adsorbed \ce{H2O} on Si in the r$^{2}$SCAN-AIMD result, that essentially does not exist in the KPCA map for the PBE-D3(BJ) sampled trajectory, is an distinct feature that can be  observed in the \ce{H2O}-\ce{SiO2} system only among the five being investigated here [\cref{fig:neutral_environments}]. 

\begin{figure}[tbh]
    \centering
    \includegraphics[width=\linewidth]{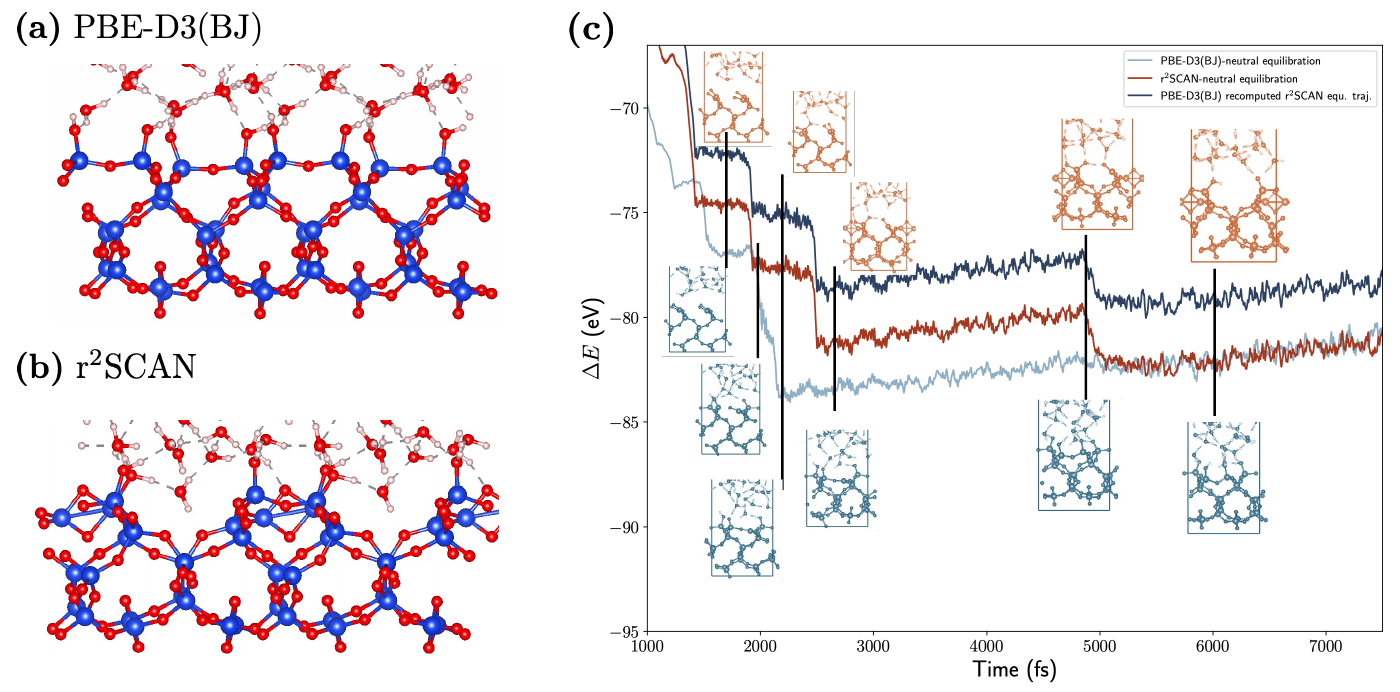}
    \caption{\textbf{Bifurcation of the \ce{H2O}-\ce{SiO2} (001) interfacial structures from AIMD runs with PBE-D3(BJ) and r$^2$SCAN functionals.} (a-b) Snapshots of water/\ce{SiO2}(001) interfacial structures from AIMD runs with PBE-D3(BJ) and r$^2$SCAN functionals. The \ce{SiO2}(001) shows two distinctively different reconstructed surface patterns when the entire sampling process, starting from equilibration, is seeded with identical initial water/\ce{SiO2}(001) configuration, but proceeded with two different functional. The difference in the reconstructed surface structures naturally leads to the differences in the deprotonation rate of water at the water/\ce{SiO2}(001) interface. (c) The evolution of the total system energy with respect to the initial structure (at the first time step) $\Delta E$, as a function of the AIMD steps, showing the \ce{SiO2} surface structure on the PBE-(D3BJ) and r$^2$SCAN  potential energy landscape diverge at around 2000 equilibration steps, with the PBE-(D3BJ) sampling entered a lower energy state at an earlier stage. As a reference, we also re-computed the PBE-D3(BJ) energies of each MD frame sampled with r$^2$SCAN, demonstrating that these are higher energy structures on the PBE energy surface.}
    \label{fig:water_SiO2_bifurcation}
\end{figure}

Structurally, such a significant difference in the hydrogen environments can be attributed to the fact that the two sampling sequences, each with a different xc-functional, albeit starting from the identical initial configuration, resulted in
two different surface reconstruction patterns for \ce{SiO2} (001) [\cref{fig:water_SiO2_bifurcation}(a-b)]. In both cases, the Si atoms at the topmost surface layer form a dimeric structure. Under PBE-D3(BJ), each surface dimer is bridged by a single oxygen atom, thus each Si atom in the dimer has a free oxygen that can accept a proton coming from the dissociated water, resulting in a higher $p_{\mathrm{deprot}}$ as per \cref{tab:dissociation_percentage_summary}. On the other hand, r$^{2}$SCAN-MD leads to a surface Si-dimer that is bridged by two oxygen atoms, which subsequently reduces the number of surface oxygen that can accept an incoming proton by half, and making it more susceptible for molecular water coming closer to the water-oxide interface, residing in the open gaps formed between two Si dimers.

Examining the evolution of system energies during the AIMD equilibration run [\cref{fig:neutral_environments}(c)] indicates that the bifurcation of the \ce{SiO2} (001) surface structure occurs at $\sim2$ ps during the $NPT$ equilibration, arising from  different pathway on how the bottom layer of the water box comes into contact with the dangling bonds of the \ce{SiO2} surface. This resulting in the sampling that proceeds on the r$^2$SCAN  energy surface entered an lower-energy state much earlier that that proceeds on the PBE-D3(BJ) energy surface, and the final surface structures [\cref{fig:water_SiO2_bifurcation}(a,b)] persist through the rest of the equilibration (and the $NVE$-production) MD runs, indicating that these structures are stable local minima on their respective energy surface. Further recomputing the energies of r$^2$SCAN equilibration trajectory with PBE-D3(BJ), indicate that the configurations generated from r$^2$SCAN samplings are of higher energies on the PBE energy landscape.

\begin{figure}[htb]
    \centering
    \includegraphics[width=0.9\linewidth]{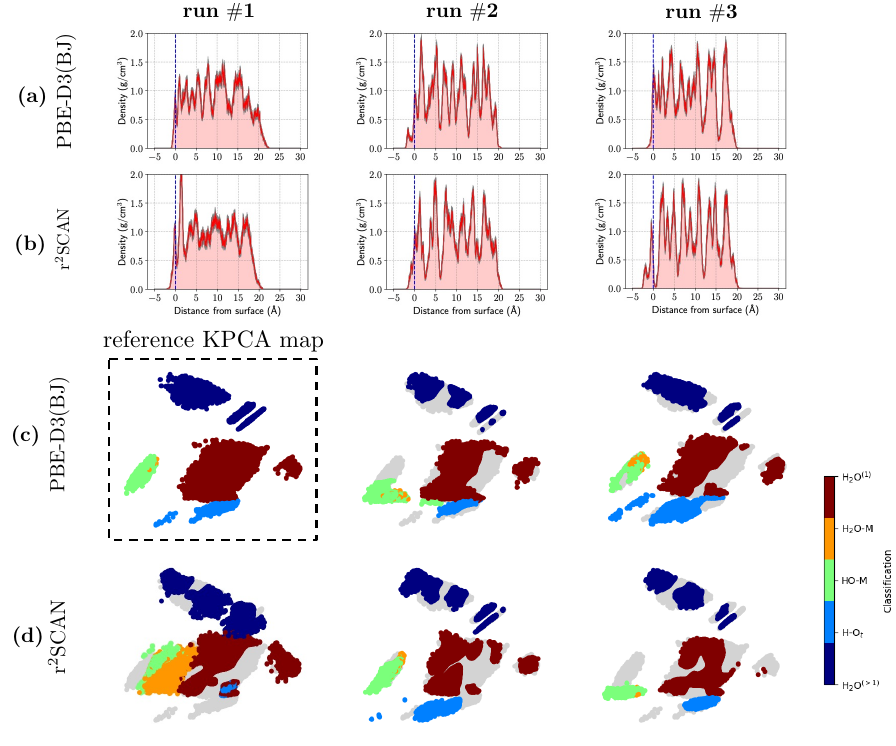}
    \caption{\textbf{Starting point and density functional dependent bifurcation of water structures on the \ce{SiO2} surface under neutral condition.} For each one of the three different initial atomistic structures (characterised by different random arrangements of the water molecules in the simulation box) constructed for the \ce{H2O}-\ce{SiO2} system, AIMD simulations (equilibration followed by production) are performed using both the PBE-D3(BJ) and r$^2$SCAN functional, and the resulting water structures on  the \ce{SiO2} surface sampled with different functionals and staring points are compared. Rows (a) and (b) show the layer-resolved density profiles of water that are computed with PBE-D3(BJ) and r$^2$SCAN functionals, respectively. Rows (c) and (d) show the maps of the hydrogen environments acquired, in which the KPCA map for run \#1 produced with the PBE-D3(BJ) is used as the reference (dashed square), to which the hydrogen environments sampled in the other AIMD runs are compared. }
    \label{fig:SiO2_neutral_env_compare}
\end{figure}

The above analyses suggest that, the distinctively different \ce{H2O}-\ce{SiO2} (001) interface structures derived from AIMD samplings with two different xc-functionals is likely the results of the sampling trajectories bifurcated through high-energy metastable states with subtle structural differences and are strongly correlated with the random initial spatial configurations of water molecules in the simulation box. To test this hypothesis, we constructed two extra initial configurations of the \ce{H2O}-\ce{SiO2} (001) systems and repeated the same AIMD sampling processes with both PBE-D3(BJ) and r$^2$SCAN functionals, that is to be compared with the results from the first set of AIMD samplings. The outcome collectively shown in \cref{fig:SiO2_neutral_env_compare} indeed support this hypothesis, whereby the KPCA-diff maps for the hydrogen environments produced from these two new r$^2$SCAN-MD samplings do not exhibit a large orange cluster as from the initial r$^2$SCAN-MD sampling, which is also reflected in the higher $p_{\mathrm{deprot}}$ values as shown in \cref{tab:dissociation_percentage_summary}. We do observe the appearances of  small branched structures of the green clusters in the KPCA map for PBE-D3(BJ) run $\#2$ and the KPCA-diff map for r$^2$SCAN run $\#3$, nevertheless, these branched clusters are predominantly representing the surface hydroxyls (HO-M), rather than undissociated \ce{H2O} (as in the KPCA-diff map for r$^2$SCAN run $\#1$). Hence we can confidently conclude that the unique interfacial structure for the \ce{H2O}-\ce{SiO2} (001) system discovered in the initial r$^2$SCAN-MD sampling in indeed an incidental discovery, which is starting-point dependent that progressed through a metastable intermediate state which bifurcated the potential energy surface  into  different stable local minima.


\subsection{Interfacial Water under the Acidic and Alkaline Conditions}

Beyond the intrinsic chemical properties of water and oxide surfaces, many chemically relevant processes often occur at the water-oxide interfaces under acidic or alkaline environments,\cite{an2021recent} which, as demonstrated by \citet{sakong2018electric}, a change in the concentration of proton can strongly alter the local electrostatic environments, resulting in different structures and behaviours of interfacial water due to changes in the protonation and deprotonation of surface functional groups, compared to those under the neutral aqueous environment. Motivated by these considerations, we extend the present investigation the structures of interfacial water at the water-oxide interface under the acidic and alkaline conditions, which are achieved by changing the total number of protons in the simulation box, while keeping the total number of electrons unchanged with respect to the neutral condition.

\subsubsection{Changes in the electrostatic potentials under acidic and alkaline environments}

Theoretically, a net change of the charge density in the water-oxide system can change the electrostatic environments of the system through introducing an additional field, that interacts with the water molecules and  oxide surfaces that are both polar, which can be long-ranged that may affect how water molecules structurally reorganise on the oxide surfaces. Therefore, before moving into discussing the details of interfacial water reorganisations, we first briefly examine the profiles of electrostatic potentials across the water/oxide interfaces, which will help us to clarify the significance of long-range effects under different electrostatic environments.  

For this purpose, we take the AMID trajectories for 3 water-oxide interfacial systems sampled with PBE-D3(BJ) under neutral, acidic and alkaline conditions, to compute and compare the planar-averaged  total electrostatic potentials along the direction normal to the water-oxide interface at the same level of theory. To account for statistical fluctuations, the planar-averaged potentials are computed for 1,000  snapshots randomly selected from each AIMD trajectory, further averaging across which will provide us with an `ensemble-averaged' description of the overall electrostatic environment of the water-oxide interfaces under different pH conditions.

\begin{figure}[htb]
    \centering
    \includegraphics[width=\linewidth]{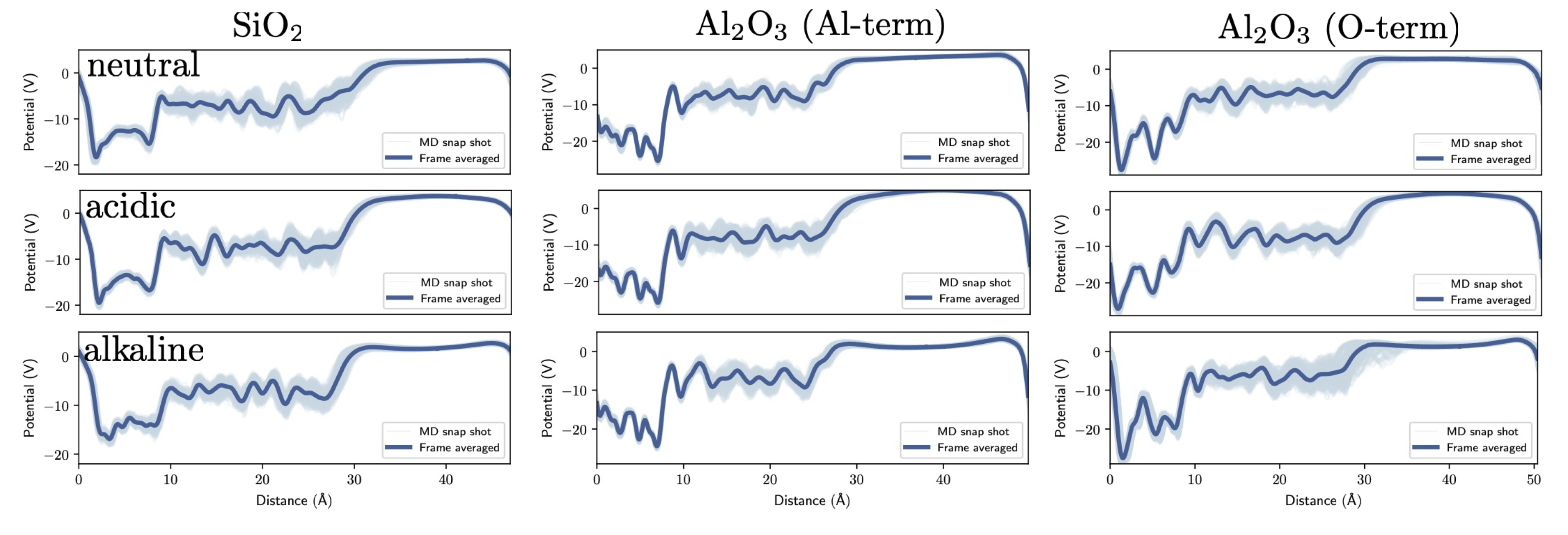}
    \caption{\textbf{Layered averaged electrostatic potentials across the water-oxide interfaces.} Here, we take the PBE-D3(BJ) AIMD trajectories from three water-oxide systems, and computed the layer-averaged electrostatic potentials across the direction normal to the water-oxide interface\cite{MacroDensity} for 1,000 randomly selected MD frames from each system (light blue), which are further averaged to obtain an `ensemble-averaged' layer-resolved electrostatic potential as shown in the dark blue curves. The oxide surfaces typically spans the distance range of 0$-$10 $\mbox{\AA}$.}
    \label{fig:layered_potentials}
\end{figure}

\cref{fig:layered_potentials} shows the as-computed layered-averaged potential profiles. It can be seen that all systems exhibit pronounced spatial variations in the electrostatic potentials in the vicinity of the boundary that separated the inorganic oxide and the molecular water layers. Generally, the oxide layer exhibit the most negative electrostatic potentials, and increase abruptly at the water-oxide boundary. Most importantly, the overall layer-averaged potential profile across the entire length of the simulation box does not show significantly noticeable variations amongst the three pH conditions examined for a given water-oxide system, with only subtle variations in the magnitude of the potential jump across the water-oxide interface, dubbed as $\Delta V_{\mathrm{interf.}}$. This suggests that, under the current approach of modifying the pH environments of the water-oxide systems, the resulting long-ranged perturbations are less significant compared to the localised water-oxide interactions, which validates our subsequent discussions focusing on the reorganisation of water structures close to the oxide surfaces. 

The above arguments can be further supported by the observations from \cref{fig:layered_potentials} that the change in $\Delta V_{\mathrm{interf.}}$ across the water-oxide interfaces amongst different pH environments are strongly dependent upon the chemical natures of the oxides and the surface terminations. More specifically, on the Al-terminated \ce{Al2O3} (0001) surface, we see almost no change in $\Delta V_{\mathrm{interf.}}$ across the three pH environments investigated, this is in stark contrast to the O-terminated \ce{Al2O3} (0001) surface, which the most significant changes in $\Delta V_{\mathrm{interf.}}$ can be observed. Under the neutral and acidic conditions, we see a more gradual change in the potential across the water-oxide interfaces, which is different to the case under the alkaline condition where a more apparent $\Delta V_{\mathrm{interf.}}$ can be observed. Finally, across the \ce{H2O}-\ce{SiO2} (001) interface, a slight increase (decrease) in $\Delta V_{\mathrm{interf.}}$ upon the decrease (increase) in pH can be observed. Overall, changes in $\Delta V_{\mathrm{interf.}}$ reflect the responsiveness of the oxide surfaces to the changing pHs of the surrounding water, that are manifested in the change of the hydrogen environments that will be further discussed below.

\subsubsection{General Observations on Interfacial Water Deprotonations}

The surface deprotonation ratios $p_{\mathrm{deprot.}}$ listed in \cref{tab:dissociation_percentage_summary} has provided us with a high-level overview on how the pH environments act synergistically with the chemistries of the oxide surfaces, that effects the driving forces for water molecules to deprotonate upon coming into the contact with different oxide surfaces, and how $p_{\mathrm{deprot.}}$ are further affected by the choice of the xc-functionals for performing the AIMD samplings. To better gauge the collective effects of pH environments and xc-functional on the surface deprotonation ratios of water, the following non-additive coupling metric $I^c$ between acidic/alkaline conditions (denoted with $c$) and the xc-functional is proposed:
\begin{equation}
    \label{eq:non-additive-metric}
    I^c=\left[p_{\mathrm{deprot.}}^{\mathrm{r}^2\mathrm{SCAN},c}-p_{\mathrm{deprot.}}^{\mathrm{r}^2\mathrm{SCAN},\mathrm{neutral}} \right]
    -
    \left[p_{\mathrm{deprot.}}^{\mathrm{PBE},c}-p_{\mathrm{deprot.}}^{\mathrm{PBE},\mathrm{neutral}} \right].
\end{equation}
Under such a definition, a large $I^c$ means that the two xc-functionals PBE-D3(BJ) and r$^2$SCAN do not merely predict different deprotonation ratios on a given surface, but also a different chemical response to the change in the electrostatic environments of the surrounding water layer.

\begin{table*}[tbh]
    \centering
    \caption{Non-additive coupling between aqueous conditions and
    exchange--correlation functionals ($I^c$) for different
    oxide--water interfaces.  For \ce{SiO2}, the PBE-D3(BJ)
    and r$^2$SCAN neutral reference trajectories are matched
    by run number. Positive (negative) values indicate a
    more positive (negative) pH-induced deprotonation response
    predicted by r$^2$SCAN relative to PBE-D3(BJ).}
    \label{tab:ph_functional_coupling}
    \small
    \begin{tabular}{lllrr}
        \hline\hline
        \textbf{Oxide surface} &
        \textbf{Neutral ref.} &
        \textbf{Acidic run} &
        $\boldsymbol{I^{\mathrm{acidic}}}$ (pp) &
        $\boldsymbol{I^{\mathrm{alkaline}}}$ (pp) \\
        \hline
        \multirow{9}{*}{\ce{SiO2} (001)}
        & \multirow{3}{*}{run \#1}
        & run \#1 & $+4.5\%$  & $+62.1\%$ \\
        & & run \#2 & $+66.4\%$ & -- \\
        & & run \#3 & $+66.6\%$ & -- \\
        \cline{2-5}
        & \multirow{3}{*}{run \#2}
        & run \#1 & $-57.1\%$ & -- \\
        & & run \#2 & $+4.8\%$ & $+0.5\%$ \\
        & & run \#3 & $+5.0\%$ & -- \\
        \cline{2-5}
        & \multirow{3}{*}{run \#3}
        & run \#1 & $-64.4\%$ & -- \\
        & & run \#2 & $-2.5\%$ & -- \\
        & & run \#3 & $-2.3\%$ & $-6.8\%$ \\
        \hline
        \ce{MgO} (001)
        & -- & -- & $-3.0\%$ & $-10.5\%$ \\
        \ce{CaO} (001)
        & -- & -- & $+20.6\%$ & $+8.6\%$ \\
        \ce{Al2O3} (0001), Al-terminated
        & -- & -- & $-6.1\%$ & $-11.8\%$ \\
        \ce{Al2O3} (0001), O-terminated
        & -- & -- & $+29.5\%$ & $+5.4\%$ \\
        \hline\hline
    \end{tabular}
\end{table*}

\cref{tab:ph_functional_coupling} listed the computed $I^c$ values across all systems and AIMD samplings performed on them. Noting that the bifurcation of the \ce{SiO2} (001) surface structures on the PBE and r$^{2}$SCAN potential energy surfaces under the neutral condition is persisted into the sampling performed under the acidic condition [see also \cref{tab:dissociation_percentage_summary} and \cref{fig:SiO2_acidic_env_compare}], therefore, here, we report the results from 3 independent AIMD runs under the acidic condition (with each starting at the same initial configurations as the corresponding run under the neutral condition plus an additional proton that is randomly added into the explicit water layer), the results are compared to those samplings performed under the neutral condition, respectively.

Overall, \cref{tab:ph_functional_coupling} shows a large variation in the values of $I^c$ across the oxide systems investigated under both the acidic and alkaline conditions, indicating that the responses to the pH environments are strongly xc-functional dependent. This is true even in systems where xc-functional-dependent surface reconstruction is not present, as reflected in $I^{\mathrm{acidic}}$ for CaO (001) and O-terminated \ce{Al2O3} (0001) surfaces. Physically, this implies that under the same perturbation to the electrostatic environment of water, one cannot expect a consistent change in the predicted behaviours of surface water upon the switching of the xc-functional from PBE to r$^2$SCAN. Furthermore, \cref{tab:ph_functional_coupling} clearly shows that $I^c$ takes both positive and negative values, indicating that r$^2$SCAN does not consistently predict an enhanced or decreased surface water deprotonation behaviour with respect to PBE-D3(BJ). It is particularly interesting to see a significant divergence of $I^{\mathrm{acidic}}$ on \ce{MgO} and \ce{CaO} (001), when the two systems possess very similar chemistry and crystal structure. 

Hence, it is evident that, neither the pH environment and the xc-functional dependent responses of the water-oxide interfacial systems maybe simply predicted based on the chemical identities of the oxides alone, and both Tables \ref{tab:dissociation_percentage_summary} and \ref{tab:ph_functional_coupling} should be used together in obtaining a complete view on how the pH environments and the choice of xc-functional affect the deprotonation behaviours of water on oxide surfaces.

With this, we shall proceed to discuss in more details, on the structures of water on oxide surfaces under acidic and alkaline conditions.

\subsubsection{Interfacial Water Layering and Structural Ordering}

\begin{figure}[p]
    \centering
    \includegraphics[width=0.9\textwidth]{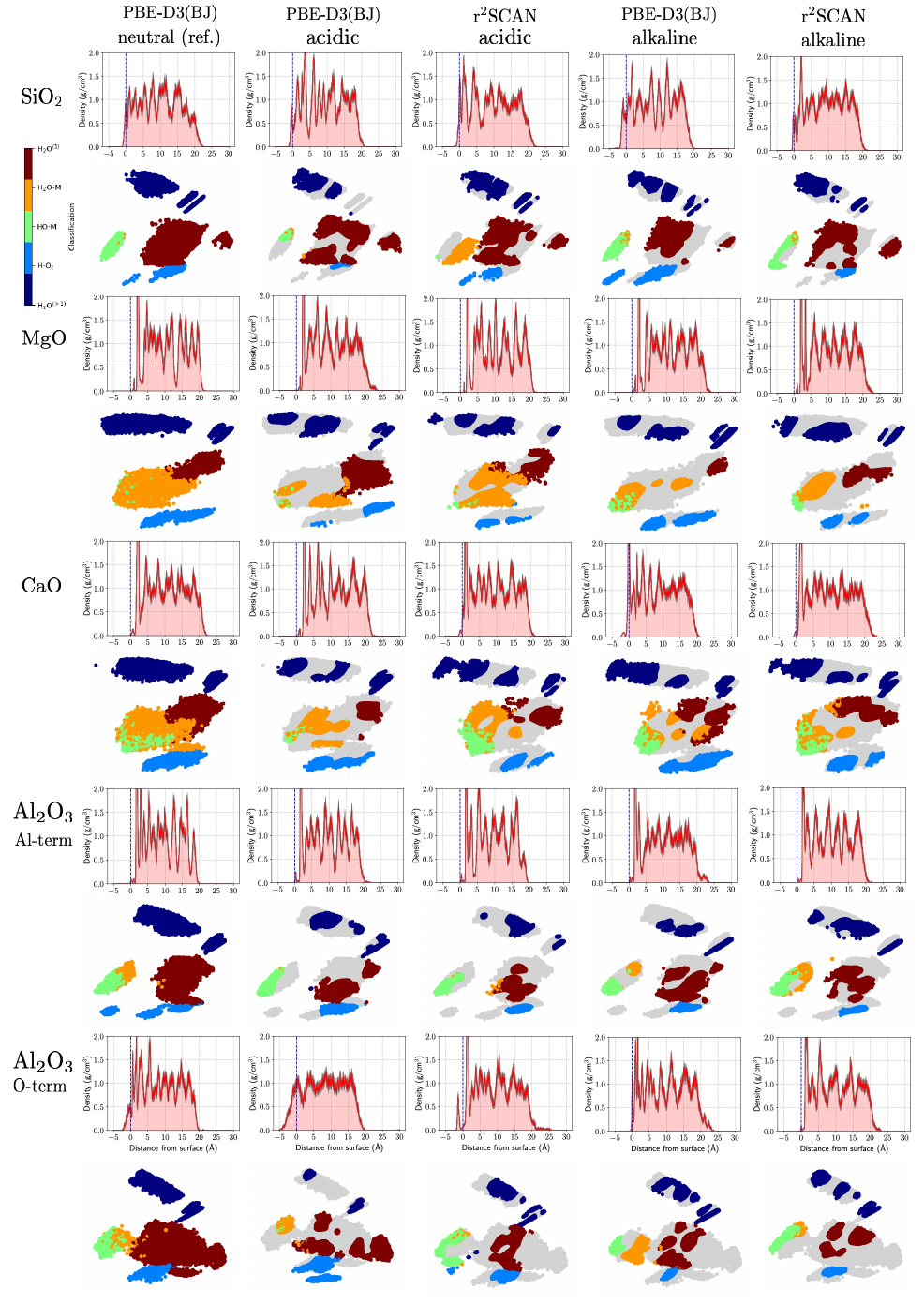}
    \caption{\textbf{Structure of water at the oxide-water interfaces under acidic and alkaline conditions.} For each system, the layer-resolved water density profile, and the KPCA-diff map (with respect to the PBE-D3(BJ) sampling result under the neutral condition) is shown. }
    \label{fig:water_acid_base_cond}
\end{figure}

The RDFs for surface water on different oxide surfaces sampled under the acidic and alkaline conditions obtained from AIMD samplings with PBE-D3(BJ) and r$^2$SCAN are shown collectively in \cref{fig:water_acid_base_cond}, which are compared to those acquired from PBE-D3(BJ) AIMD sampling under the neutral condition as references. It can be seen from \cref{fig:water_acid_base_cond} that, changing the pH environments did not lead to a fundamental change in the distinct oscillating features in the density RDFs, indicating the persistence of the structural ordering of water at the water-oxide interfaces. A notable exception is the water structure on the O-terminated \ce{Al2O3} (0001) surface from PBE-AIMD sampled under the acidic condition, which exhibits substantial broadening and weakened layered structures.

More specifically, changes in the density RDFs with respect to the reference RDFs  predominantly appear as localised changed near the water-oxide interfaces, which are only qualitatively noticeable in certain systems, such as the RDF acquired from the AIMD trajectory sampled with r$^2$SCAN on \ce{SiO2} surface under the alkaline condition, which is in line with the result for the large  $I^c$  value ($62.1 \%$, \cref{tab:ph_functional_coupling}). In order to obtain more detailed information on how the change of the density RDF in the vicinity of the water-oxide surfaces is correlated with the redistribution of the water structures in each water-oxide system, we will proceed to examine the KPCA(-diff) maps in the next section. 

\subsubsection{Atomistic Environments of Hydrogen as Revealed by KPCA}

In align with \cref{sect:KPCA-neutral}, here, we shall discuss the atomistic environment of hydrogens in the explicit water layer on different oxide surfaces as revealed in \cref{fig:water_acid_base_cond}, that are acquired from AIMD samplings under the acidic and alkaline environments with two different xc-functionals. 

\begin{enumerate}
    \item \textbf{\ce{SiO2} (001) surface}: Results from \cref{tab:ph_functional_coupling} show that, under the condition that the reconstruction patterns for the  \ce{SiO2} (001) surface remain unchanged, thus ignoring the influence from the xc-functional-dependent bifurcation of the PES, then the values of $I^c$ are usually within a few percent upon the changes of the pH environments, indicating that on the \ce{SiO2} (001) surface, the dependency of water structures upon the pH environments are generally weak.  On the KPCA-diff maps (first row of \cref{fig:water_acid_base_cond}), under both the acidic and alkaline conditions, the most notable changes occur in the blue (H-O$_t$) and the dark red (\ce{H2O}$^{(1)}$) clusters. Taking into account that no significant changes in $p_{\mathrm{deprot.}}$ with respect to the pH environments are observable (\cref{tab:dissociation_percentage_summary}), the information shown in the KPCA-diff maps therefore is not reflecting in the change of relative populations amongst different hydrogen environments, but predominantly a rearrangements of those in the \ce{H2O}-\ce{SiO2} (001) system upon a change of the pH environment.

    \item \textbf{\ce{MgO} (001) surface}: For this particular system, the reference KPCA map is already dominated by the yellow cluster that corresponds to the undissociated water adsorbed on the metal site (\ce{H2O}-M). The decreases in the value of $p_{\mathrm{deprot.}}$ upon the change of pH irrespective to the choice of xc-functional used for AIMD sampling, are predominantly reflected in the relative changes occurring between the orange (\ce{H2O}-M) and dark red (\ce{H2O}$^{(1)}$) clusters (second row  of \cref{fig:water_acid_base_cond}). Under the acidic condition, for instance, the PBE-result reveal a significant expansion in the \ce{H2O}$^{(1)}$, thus reduces the likelihood for the \ce{H2O}-M structures to occur. In contrary, the reduced $p_{\mathrm{deprot.}}$ as seen in the r$^2$SCAN result under the acidic condition is primarily reflected in the increasing amount of the \ce{H2O}-M environment across the entire orange cluster. Hence, the KPCA-diff map suggests a strong structural arrangement in the first two layer of water molecules that are spatially the closest to the \ce{MgO} (001) surface, can be expected upon the change of the pH environment, which is also sensitive to the choice of the xc-functional. 

    \item \textbf{\ce{CaO} (001) surface}: Under the acidic condition, one sees a large discrepancy in $p_{\mathrm{deprot.}}$ between PBE-D3(BJ) and the r$^2$SCAN results, which is reflected in the KPCA-diff maps (third row of \cref{fig:water_acid_base_cond}) as the notable changes in the distributions of HO-M (green clusters corresponding to the surface hydroxyls) computed from these two AIMD trajectories. One can also observe the enhancements in the regions corresponding to the HO-M and H-O$_t$ structures under the alkaline conditions in the AIMD trajectories sampled by both xc-functionals. Hence the KPCA-maps for the \ce{H2O}-\ce{CaO} (001) systems have provided us with a clear illustration on the interplay between pH environment and the functional dependencies in determining the structures of water on the \ce{CaO} (001) surface.

    \item \textbf{\ce{Al2O3} (0001) surfaces}: The $p_{\mathrm{deprot.}}$ values (\cref{tab:dissociation_percentage_summary}) suggest that, across all the three pH conditions studied here, one could generally expect a strong competition between molecularly adsorbed state and chemical dissociations of water when it comes in contact with the surface. 
    
    More specifically, on the Al-terminated surface (fourth row of \cref{fig:water_acid_base_cond}), under the acidic condition, one sees that the enhancements in the HO-M structures (green cluster) and the H-O$_t$ structures (blue cluster) are concentrated within narrow regions, indicating a rising preferences over a small range of surface hydroxyl configurations. Under the alkaline condition,  these changes are further accompanied with a significant reorganisation of the \ce{H2O}-M structures, as indicated by the orange cluster. 
    
    For the O-terminated surface (fifth row of \cref{fig:water_acid_base_cond}), the reference KPCA map is dominated by a diverse range of the \ce{H2O}$^{(1)}$ environments. Under the acidic condition, PBE-AIMD sampling leads to a dominant enrichment in the \ce{H2O}-M configurations, whereas an enrichment in the surface hydroxyls is seen from the r$^2$SCAN results, reflecting the large dependency of the surface water structures upon the choice of the xc-functional under the acidic condition (\cref{tab:dissociation_percentage_summary}). Under the alkaline condition, both xc-functionals predicted an increase in $p_{\mathrm{deprot.}}$, and the KPCA-diff maps show how the system responded to such an increase differently that is dependent upon the xc-functional. Here, PBE-AIMD shows a sizeable enhancement in the \ce{H2O}-M environment alongside with the HO-M environments, suggesting that the functional is biasing towards a strong water-surface contact that leads to a preference in the surface water dissociation. On the other hand, r$^2$SCAN leads to more surface hydroxyls with a minor structural re-arrangements in the molecularly adsorbed \ce{H2O}.
\end{enumerate}

\subsection{Dynamics of Hydrogen Bonds}

\cref{tab:hb-condition-resolved} summarised the results of the hydrogen bond dynamics that are analysed in accordance to the methodologies outlined in \cref{sec:h_bond_dynamic_method}, from which we can see that the WW and WO hydrogen bonds exhibit very different dynamical behaviours in the water-oxide systems at the room temperature.

\begin{table*}[tbh]
\centering
\caption{Summary of the water-water and water-oxide hydrogen bond occupancies and lifetimes determined from AIMD samplings on different water-oxide systems. Note that the number of hydrogen bonds per frame is only meaningful to be compared within a given water-oxide system studied, as they are not normalised by the total number of explicit water molecules in the simulation box, which is different across different chemical systems.}
\label{tab:hb-condition-resolved}
\small 
\begin{tabular}{@{}ll
>{\raggedright\arraybackslash}p{1.8cm}
>{\raggedright\arraybackslash}p{1.8cm}
>{\raggedright\arraybackslash}p{2.1cm}
>{\raggedright\arraybackslash}p{2cm}
>{\raggedright\arraybackslash}p{1.8cm}
>{\raggedright\arraybackslash}p{2.1cm}
>{\raggedright\arraybackslash}p{2cm}@{}}
\hline\hline
&&&
\multicolumn{3}{l}{\textbf{Water-Water Hydrogen Bonds}}&
\multicolumn{3}{l}{\textbf{Water-Oxide Hydrogen Bonds}}\\
\hline
\textbf{system} &
\textbf{functional} &
\textbf{condition} / \textbf{run} &
\textbf{bonds/frame} &
\textbf{occupancy (\%) mean/median} &
\textbf{lifetime (fs) mean/median} &
\textbf{bonds/frame} &
\textbf{occupancy (\%) mean/median} &
\textbf{lifetime (fs) mean/median} \\
\hline
SiO$_2$ & PBE & acidic/run \#$1$ & $107.77$ & $33.0\,/\,14.9$ & $119.2\,/\,42.0$ & $4.58$ & $65.4\,/\,92.9$ & $151.7\,/\,40.0$ \\
SiO$_2$ & PBE & acidic/run \#$2$ & $101.51$ & $39.7\,/\,24.0$ & $102.0\,/\,41.0$ & $5.50$ & $45.8\,/\,45.9$ & $92.5\,/\,31.0$ \\
SiO$_2$ & PBE & acidic/run \#$3$ & $101.95$ & $39.7\,/\,23.8$ & $102.2\,/\,40.0$ & $3.86$ & $35.1\,/\,13.7$ & $100.2\,/\,41.0$ \\
SiO$_2$ & PBE & basic & $106.68$ & $29.0\,/\,7.4$ & $114.8\,/\,42.0$ & $3.19$ & $35.5\,/\,1.3$ & $110.2\,/\,41.0$ \\
SiO$_2$ & PBE & neutral/run \#$1$ & $107.28$ & $34.5\,/\,16.6$ & $115.2\,/\,43.0$ & $3.22$ & $21.5\,/\,1.1$ & $79.9\,/\,36.0$ \\
SiO$_2$ & PBE & neutral/run \#$2$ & $103.79$ & $50.9\,/\,59.6$ & $117.1\,/\,46.0$ & $6.93$ & $36.5\,/\,33.9$ & $111.5\,/\,37.0$ \\
SiO$_2$ & PBE & neutral/run \#$3$ & $102.41$ & $32.4\,/\,15.7$ & $100.3\,/\,41.0$ & $3.80$ & $29.2\,/\,1.7$ & $89.8\,/\,34.0$ \\
SiO$_2$ & r$^2$SCAN & acidic/run \#$1$ & $101.60$ & $23.7\,/\,6.9$ & $94.1\,/\,41.0$ & $3.18$ & $24.5\,/\,6.3$ & $82.6\,/\,39.0$ \\
SiO$_2$ & r$^2$SCAN & acidic/run \#$2$ & $98.57$ & $28.9\,/\,12.4$ & $90.0\,/\,38.0$ & $3.10$ & $28.2\,/\,2.1$ & $89.1\,/\,36.0$ \\
SiO$_2$ & r$^2$SCAN & acidic/run \#$3$ & $101.04$ & $37.0\,/\,11.1$ & $94.4\,/\,38.0$ & $3.09$ & $25.8\,/\,13.9$ & $55.2\,/\,25.0$ \\
SiO$_2$ & r$^2$SCAN & basic & $104.52$ & $21.3\,/\,3.3$ & $98.6\,/\,40.0$ & $3.12$ & $44.5\,/\,23.1$ & $170.5\,/\,56.0$ \\
SiO$_2$ & r$^2$SCAN & neutral/run \#$1$ & $102.59$ & $18.6\,/\,2.7$ & $94.9\,/\,40.0$ & $2.39$ & $23.9\,/\,0.9$ & $91.9\,/\,35.0$ \\
SiO$_2$ & r$^2$SCAN & neutral/run \#$2$ & $100.34$ & $34.8\,/\,11.8$ & $92.0\,/\,40.0$ & $4.02$ & $28.7\,/\,19.0$ & $80.8\,/\,38.0$ \\
SiO$_2$ & r$^2$SCAN & neutral/run \#$3$ & $96.81$ & $30.7\,/\,11.8$ & $86.3\,/\,38.0$ & $4.76$ & $47.6\,/\,45.7$ & $83.3\,/\,28.0$ \\\hline
MgO & PBE & acidic & $78.13$ & $29.7\,/\,3.1$ & $110.4\,/\,40.0$ & $0.81$ & $7.3\,/\,0.2$ & $51.6\,/\,14.0$ \\
MgO & PBE & basic & $78.34$ & $25.6\,/\,4.0$ & $102.4\,/\,39.0$ & $0.05$ & $0.3\,/\,0.1$ & $9.3\,/\,8.0$ \\
MgO & PBE & neutral & $78.29$ & $28.7\,/\,5.5$ & $115.4\,/\,40.0$ & $0.06$ & $0.5\,/\,0.3$ & $8.5\,/\,8.0$ \\
MgO & r$^2$SCAN & acidic & $74.28$ & $25.6\,/\,3.5$ & $96.3\,/\,40.0$ & $0.02$ & $0.2\,/\,0.2$ & $7.3\,/\,7.0$ \\
MgO & r$^2$SCAN & basic & $72.91$ & $17.6\,/\,3.0$ & $85.3\,/\,34.0$ & $0.06$ & $0.6\,/\,0.7$ & $8.5\,/\,8.0$ \\
MgO & r$^2$SCAN & neutral & $73.89$ & $18.7\,/\,2.9$ & $89.8\,/\,37.0$ & $0.11$ & $0.9\,/\,0.6$ & $9.3\,/\,8.0$ \\\hline
CaO & PBE & acidic & $105.84$ & $28.6\,/\,8.5$ & $115.0\,/\,42.0$ & $0.36$ & $2.3\,/\,1.0$ & $12.5\,/\,12.0$ \\
CaO & PBE & basic & $101.37$ & $22.7\,/\,5.2$ & $106.3\,/\,39.0$ & $2.53$ & $25.3\,/\,4.1$ & $36.8\,/\,21.0$ \\
CaO & PBE & neutral & $103.57$ & $23.9\,/\,4.5$ & $107.3\,/\,40.0$ & $1.25$ & $7.4\,/\,0.5$ & $26.2\,/\,18.0$ \\
CaO & r$^2$SCAN & acidic & $97.22$ & $16.7\,/\,4.1$ & $90.1\,/\,38.0$ & $2.51$ & $11.4\,/\,0.4$ & $53.6\,/\,22.0$ \\
CaO & r$^2$SCAN & basic & $96.34$ & $16.1\,/\,4.5$ & $87.4\,/\,38.0$ & $1.74$ & $12.4\,/\,1.9$ & $25.0\,/\,17.0$ \\
CaO & r$^2$SCAN & neutral & $99.15$ & $19.9\,/\,4.6$ & $89.7\,/\,38.0$ & $0.39$ & $2.8\,/\,1.8$ & $14.2\,/\,12.0$ \\\hline
Al$_2$O$_3$ O-term & PBE & acidic & $80.40$ & $28.5\,/\,3.2$ & $100.4\,/\,40.0$ & $4.14$ & $15.3\,/\,0.9$ & $97.0\,/\,32.0$ \\
Al$_2$O$_3$ O-term & PBE & basic & $78.61$ & $16.9\,/\,3.5$ & $96.3\,/\,38.0$ & $3.79$ & $22.3\,/\,3.5$ & $71.2\,/\,19.0$ \\
Al$_2$O$_3$ O-term & PBE & neutral & $81.52$ & $16.5\,/\,2.5$ & $104.1\,/\,39.0$ & $3.43$ & $12.7\,/\,0.2$ & $71.2\,/\,22.0$ \\
Al$_2$O$_3$ O-term & r$^2$SCAN & acidic & $79.74$ & $21.4\,/\,2.8$ & $89.9\,/\,39.0$ & $3.89$ & $15.0\,/\,0.9$ & $109.1\,/\,42.0$ \\
Al$_2$O$_3$ O-term & r$^2$SCAN & basic & $80.80$ & $17.1\,/\,5.2$ & $94.4\,/\,39.0$ & $2.63$ & $29.2\,/\,3.3$ & $101.3\,/\,30.0$ \\
Al$_2$O$_3$ O-term & r$^2$SCAN & neutral & $75.60$ & $16.3\,/\,3.5$ & $89.7\,/\,38.0$ & $6.06$ & $24.2\,/\,1.3$ & $71.7\,/\,28.0$ \\\hline
Al$_2$O$_3$ Al-term & PBE & acidic & $80.07$ & $25.7\,/\,8.9$ & $108.9\,/\,40.0$ & $3.05$ & $25.4\,/\,2.3$ & $56.3\,/\,20.0$ \\
Al$_2$O$_3$ Al-term & PBE & basic & $81.45$ & $29.9\,/\,4.7$ & $109.7\,/\,41.0$ & $2.92$ & $36.5\,/\,1.3$ & $227.6\,/\,41.5$ \\
Al$_2$O$_3$ Al-term & PBE & neutral & $80.41$ & $29.8\,/\,7.5$ & $108.1\,/\,41.0$ & $2.91$ & $24.2\,/\,0.1$ & $161.0\,/\,36.0$ \\
Al$_2$O$_3$ Al-term & r$^2$SCAN & acidic & $75.84$ & $18.8\,/\,4.3$ & $94.3\,/\,39.0$ & $3.60$ & $15.6\,/\,1.7$ & $107.6\,/\,35.0$ \\
Al$_2$O$_3$ Al-term & r$^2$SCAN & basic & $77.91$ & $19.1\,/\,4.5$ & $97.3\,/\,39.0$ & $2.38$ & $15.9\,/\,3.6$ & $120.9\,/\,34.0$ \\
Al$_2$O$_3$ Al-term & r$^2$SCAN & neutral & $80.11$ & $28.6\,/\,5.0$ & $106.5\,/\,40.0$ & $2.47$ & $16.5\,/\,0.6$ & $93.9\,/\,34.0$ \\
\hline\hline
\end{tabular}
\end{table*}

For the WW hydrogen bonds, \cref{tab:hb-condition-resolved} reveals that their dynamics are broadly similar across the five chemical systems investigated here. On the \ce{SiO2} (001) surface, the WW hydrogen bonds show slightly larger occupancies, with PBE/neutral/run \#2 being clearly the exceptional outlier. AIMD samplings performed with r$^2$SCAN lead to a slightly lower ($\sim2-6\%$) occupancies compared to that of PBE, however, the hydrogen bonding lifetimes predicted from these two functionals are generally similar to each other, lying in the range of 38 to 42 fs, clearly indicating that these two metrics are measuring the two different aspects of the hydrogen bond dynamics in the system. Hence, the above analysis shows that any electrostatic effects from the surface to the water layer (\emph{c.f.} \cref{fig:layered_potentials}) are expected to be short-ranged and would not significantly affect the dynamics of WW interactions, despite being close to the water-oxide interface.

On the other hand, it can be seen from \cref{tab:hb-condition-resolved} that, the dynamics of the WO hydrogen bonds are more sensitive to the chemical natures of the oxide surfaces. In particular, the \ce{MgO} (001) surface shows the least number of such hydrogen bonds whereas the \ce{SiO2} (001) surface strongly favours the hydrogen bonding with water molecules. 

Lastly, both the statistical distributions for the hydrogen bond occupancies and lifetimes are positively skewed for all systems investigated here, as the means of the distributions are larger than the medians. In particular, the degrees of skewness in the distributions of the lifetimes as predicted by PBE are generally larger than those predicted by r$^2$SCAN. These show that a substantial fraction of hydrogen bonds in the system exhibit lower occupancies and shorter lifetime, but a subset of those may persist disproportionally, reflecting the heterogeneity in the dynamics of the aqueous environments. 

\section{Conclusions and Future Outlooks}

The rapid developments in atomistic materials modelling continues to break the limitations in both the time and size scales, enable us to collect statistically meaningful data to uncover the intriguing interactions among materials systems that are practically relevant, but challenging to be studied with the traditional approaches. These capabilities are further enriched by the developments of AI foundational models, that promise the further investigations of these challenging materials systems more efficiently and accurately. Success of these AI-driven approaches relies on the continuous and methodologically consistent generations of new atomistic materials data, for training and fine-tuning the foundational models, while also enabling us to understand a diverse set of materials properties, which are otherwise difficult to attain experimentally. 

One of these materials systems are the oxides in aqueous environments under different pH at room temperature, in which the present work represents our initial contributions in filling this gaps in the materials datasets. This initial release consists of five water-oxide systems, upon which explicit solvent atomistic AIMDs were performed, under 3 different nominal pH environment, each with two different xc functionals [PBE--D3(BJ) and r$^2$SCAN.] In addition to the collection of data, that may be used for subsequent model training, our main contribution here is to further extend an existing unsupervised learning approach that analyses the chemical environments of hydrogens in the water-oxide system, to enable us in establishing a visually intuitive understanding on how the structures of water, and their interactions with the oxide surfaces, are collectively affected by the changes in the pH environments, as well as the way exchange-correlation effects are treated in the electronic structure theory.

Fundamentally, the AIMD-based approach presented in this work constitutes an unbiased and physics-driven way to determine the most probable surface and water structures upon the establishment of a mutual interaction with each other. From here, a particularly interesting observation is the bifurcation of the \ce{SiO2} (001) surface structures during the equilibration process, which resulted in drastically different surface environments that both may be expected to exist in realistic situations. Such an observation clearly reflects the complexity of surface behaviours in materials, and highlight the importance of generating diverse material datasets that will ultimately contribute towards the training of physically meaningful AI models for materials chemistry.

As an ongoing project, we envisage to continuously enriching the content of our water-oxide AIMD database by including more oxide systems, with the additional possibilities of including external electrostatic bias potentials,\cite{mattoso2026user}   and the results will be released with corresponding analysis updated in this arXiv preprint when the data becomes available. We hope that our contributions will further facilitate the future advances of atomistic materials modelling in realistic environments, particularly relevant to the field of electrochemistry, as well as the development of mathematical tools in understanding the complex atom-atom and electronic interactions in heterogeneous materials systems.

\section*{Data Availability}
All AIMD data for our water-oxide database is stored in the Harvard Dataverse, which can be freely accessed from \url{https://dataverse.harvard.edu/dataverse/water-oxide-explicit-solvent-aimd}. The Python scripts associated with the present work can be found in the GitHub repository \url{https://github.com/yangjackie/futuremat}.

\section*{Acknowledgements}

Computational resources provided by the GPU clusters at the UNSW Katana supercomputer,\cite{katana} and the Gadi supercomputer from NCI (National Computing Infrastructures) under the project \texttt{dy3}, are acknowledged. The use of ChatGPT in assisting the data analysis (in particular, the hydrogen bond dynamics) is also acknowledged. 

\bibliography{ref.bib}

\newpage
 
\setcounter{section}{0}
\setcounter{figure}{0}

\renewcommand{\thesection}{S\arabic{section}}
\renewcommand{\thesubsection}{S\arabic{section}.\arabic{subsection}}

\renewcommand{\thefigure}{S\arabic{figure}}

\section*{Appendix}



\begin{figure}[htb]
    \centering
    \includegraphics[width=\linewidth]{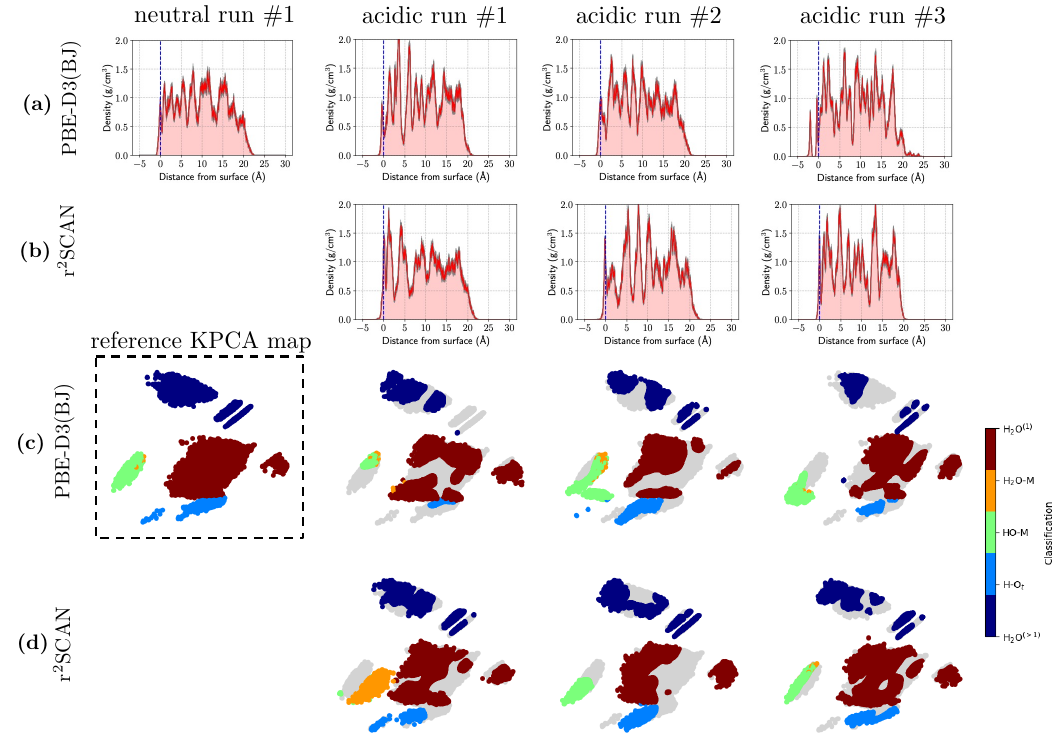}
    \caption{\textbf{Starting point and density functional dependent bifurcation of water structures on the \ce{SiO2} surface under acidic condition.} Taking the initial atomistic structures for neutral condition sampling (\cref{fig:SiO2_neutral_env_compare}) and (randomly) adding an extra hydrogen atom, the samplings are rerun for the \ce{H2O}-\ce{SiO2} system under acidic condition. Here, the KPCA map for the hydrogen environments sampled from run \#1 using PBE-D3(BJ) is used as the reference distribution, to which the hydrogen environments sampled under the acidic condition are compared. }
    \label{fig:SiO2_acidic_env_compare}
\end{figure}

\clearpage

\begin{figure}
    \centering
    \includegraphics[width=\linewidth]{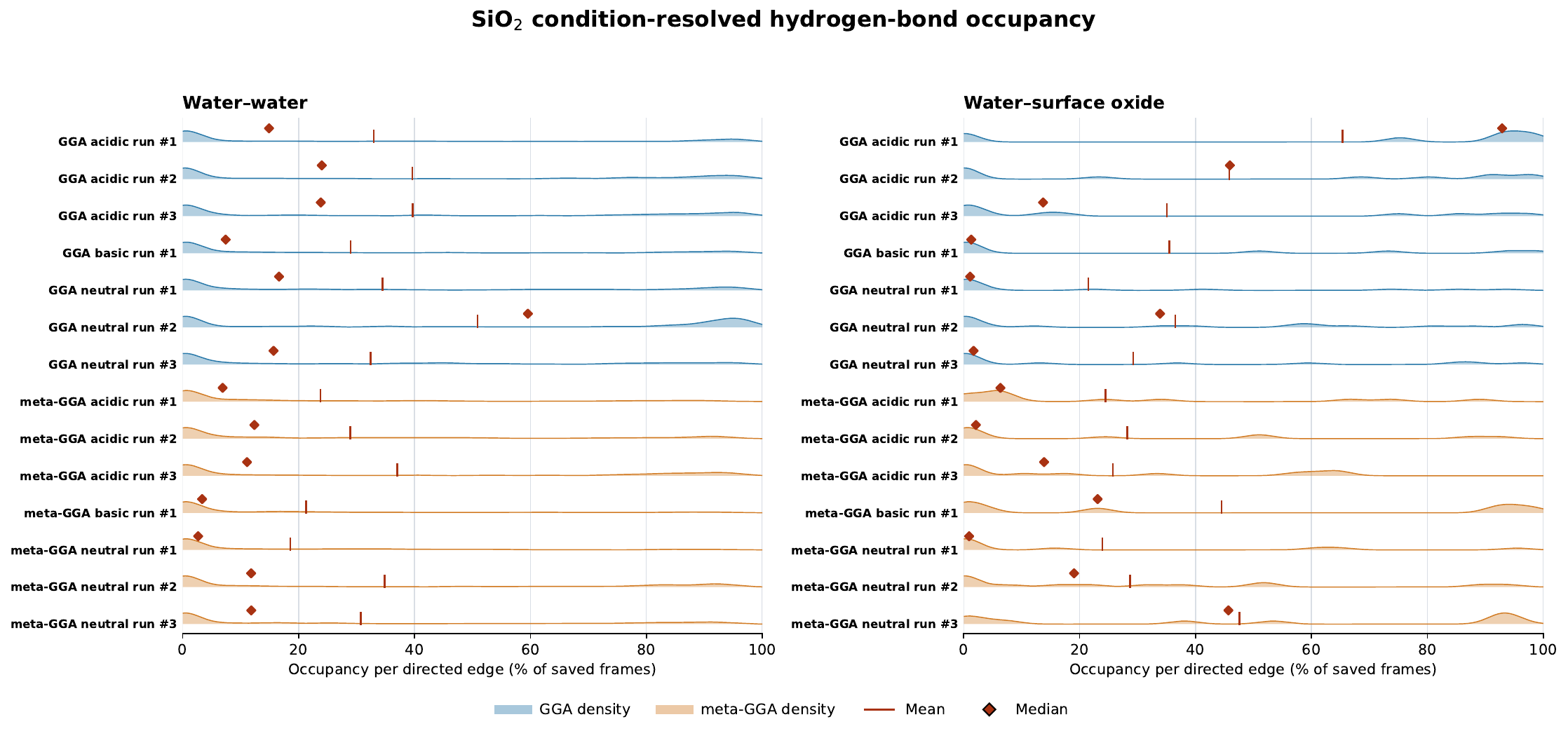}
    \caption{\textbf{Bond occupancy distributions}. Condition-resolved distributions of directed hydrogen-bond edge occupancy for \ce{H2O}-\ce{SiO2} (001) system. The left and right panels show WW and WO hydrogen bonds, respectively. Each density profile summarises the occupancy of distinct donor–acceptor oxygen pairs, where occupancy is the fraction of saved trajectory frames in which a pair satisfies the hydrogen-bond criteria. Colours distinguish GGA and meta-GGA calculations. The vertical line and diamond mark the mean and median occupancy, respectively. \ce{SiO2} runs are numbered within each functional and condition series. }
    \label{fig:H2O_SiO2_mp_554089_occupancy}
\end{figure}

\begin{figure}
    \centering
    \includegraphics[width=\linewidth]{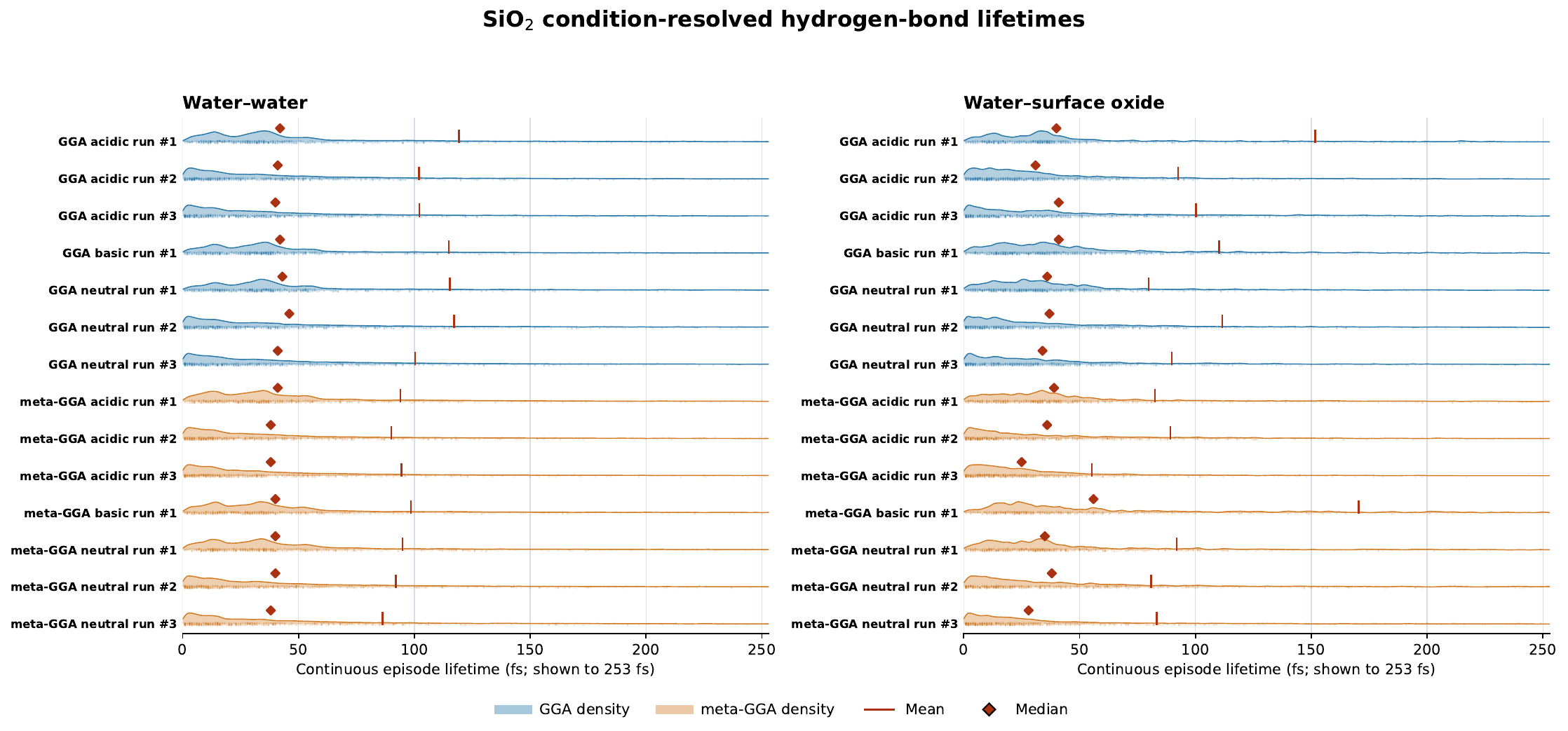}
    \caption{\textbf{Continuous bond lifetimes distributions}. Distributions of continuous hydrogen-bond episode lifetimes for \ce{H2O}-\ce{SiO2} (001) system. The left and right panels show WW and WO hydrogen bonds, respectively. An episode is a consecutive sequence of saved frames in which the same directed donor–acceptor pair satisfies the hydrogen bond criteria; an absent of the hydrogen bond ends the episode, and a later reformation of such bond is counted as a new episode. Lifetimes were calculated as the number of consecutive frames multiplied by the trajectory time step (1 fs). Colours distinguish GGA and meta-GGA calculations. The vertical line and diamond mark the mean and median lifetime, respectively. }
    \label{fig:H2O_SiO2_mp_554089_lifetime}
\end{figure}

\clearpage

\begin{figure}
    \centering
    \includegraphics[width=\linewidth]{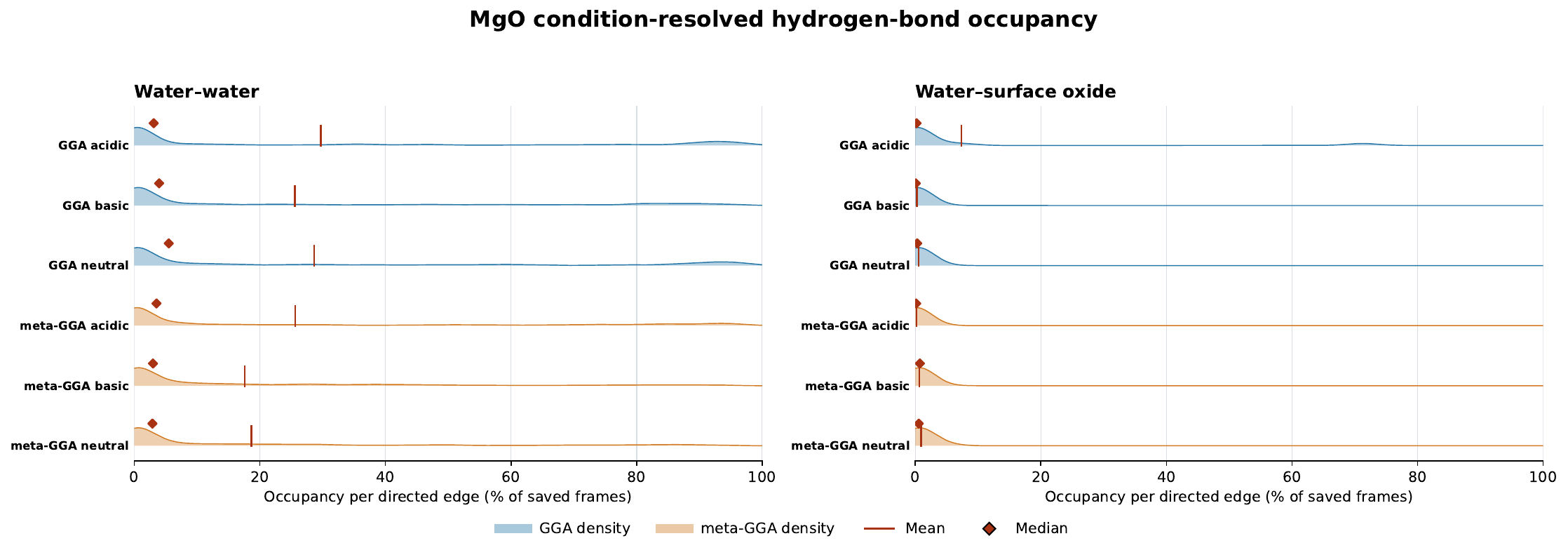}
    \caption{\textbf{Bond occupancy distributions}. Condition-resolved distributions of directed hydrogen-bond edge occupancy for \ce{H2O}-\ce{MgO} (001) system.}
    \label{fig:H2O_MgO_mp_1265_occupancy}
\end{figure}

\begin{figure}
    \centering
    \includegraphics[width=\linewidth]{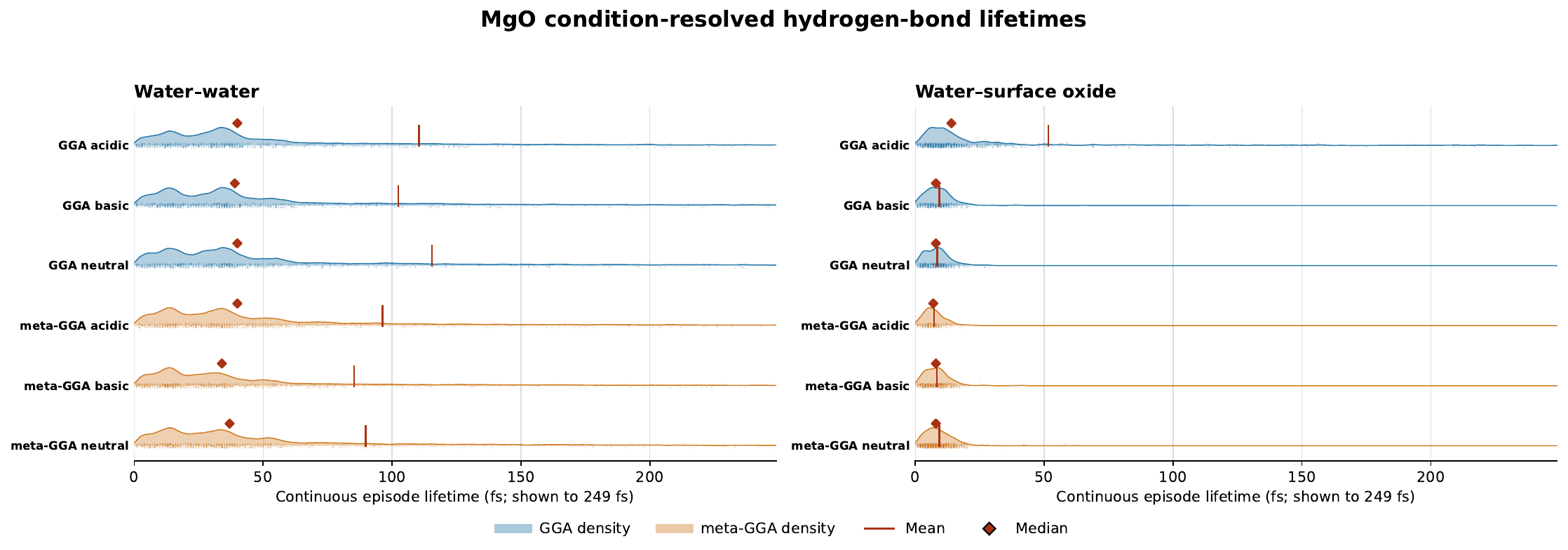}
    \caption{\textbf{Continuous bond lifetimes distributions}. Distributions of continuous hydrogen-bond episode lifetimes for \ce{H2O}-\ce{MgO} (001) system.}
    \label{fig:H2O_MgO_mp_1265_lifetime}
\end{figure}

\clearpage

\begin{figure}
    \centering
    \includegraphics[width=\linewidth]{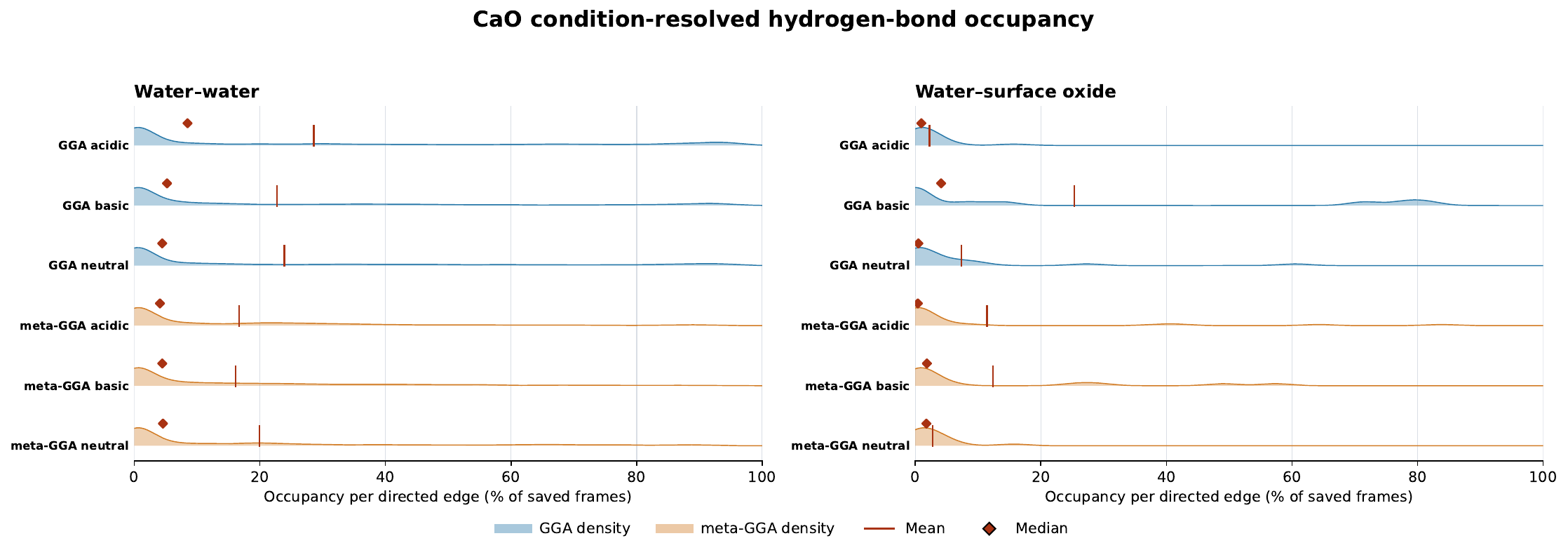}
    \caption{\textbf{Bond occupancy distributions}. Condition-resolved distributions of directed hydrogen-bond edge occupancy for \ce{H2O}-\ce{CgO} (001) system.}
    \label{fig:H2O_CaO_mp_2605_occupancy}
\end{figure}

\begin{figure}
    \centering
    \includegraphics[width=\linewidth]{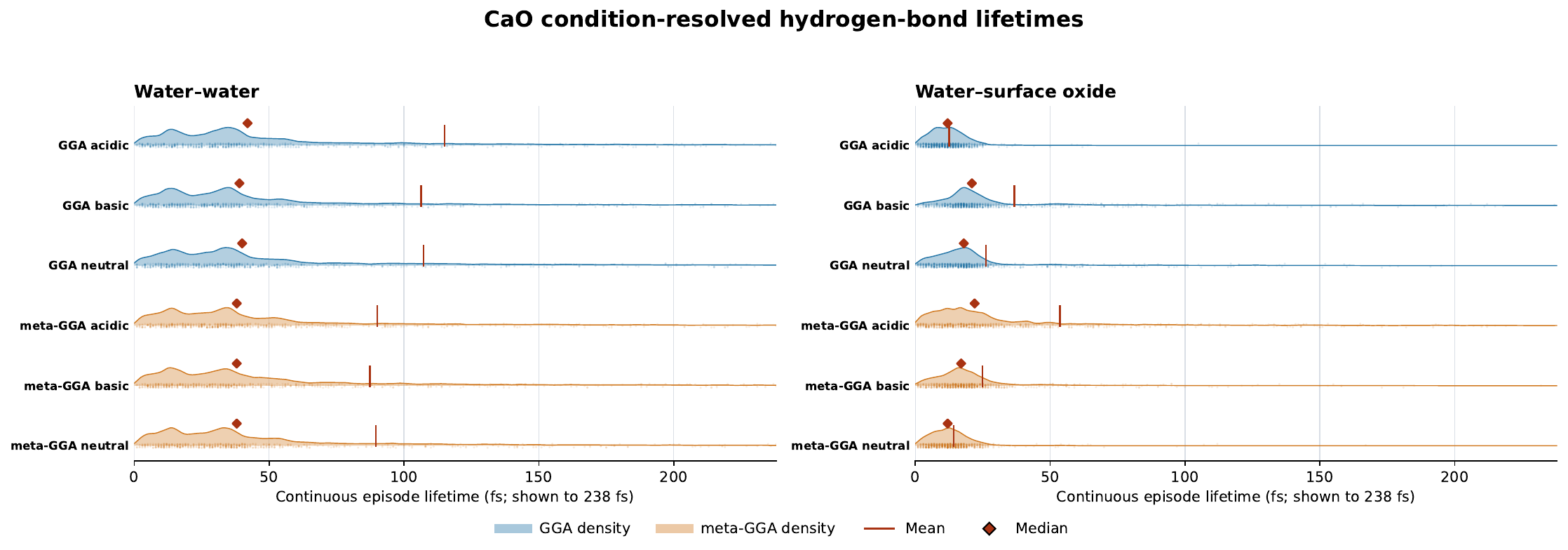}
    \caption{\textbf{Continuous bond lifetimes distributions}. Distributions of continuous hydrogen-bond episode lifetimes for \ce{H2O}-\ce{CaO} (001) system.}
    \label{fig:H2O_CaO_mp_2605_lifetime}
\end{figure}

\clearpage

\begin{figure}
    \centering
    \includegraphics[width=\linewidth]{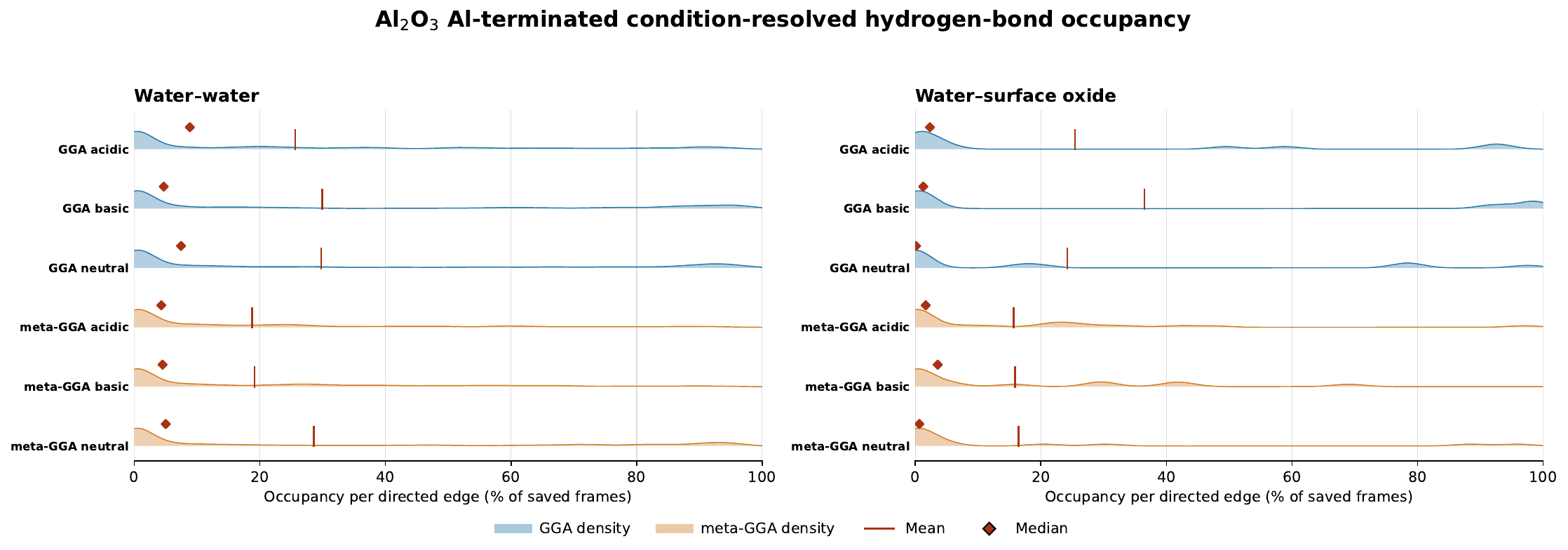}
    \caption{\textbf{Bond occupancy distributions}. Condition-resolved distributions of directed hydrogen-bond edge occupancy for \ce{H2O}-Al-terminated-\ce{Al2O3} (0001)  system.}
    \label{fig:H2O_Al2O3_Al_term_mp_1143_occupancy}
\end{figure}

\begin{figure}
    \centering
    \includegraphics[width=\linewidth]{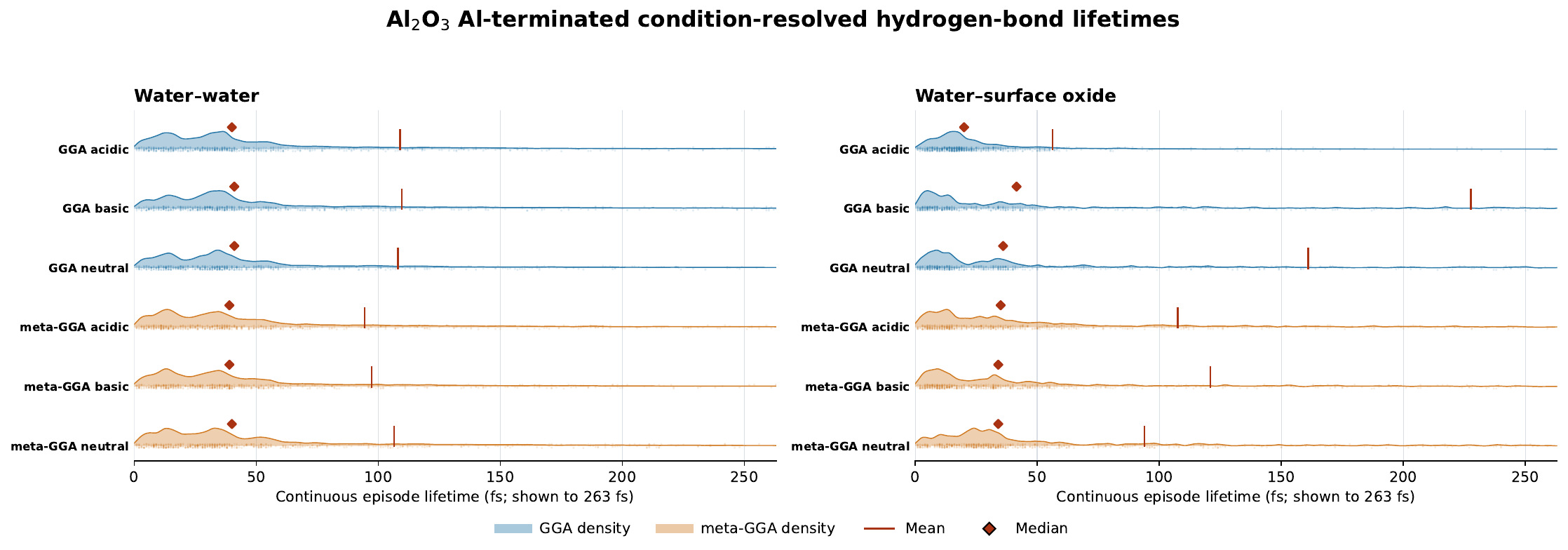}
    \caption{\textbf{Continuous bond lifetimes distributions}. Distributions of continuous hydrogen-bond episode lifetimes for \ce{H2O}-Al-terminated-\ce{Al2O3} (0001) system.}
    \label{fig:H2O_Al2O3_Al_term_mp_1143_lifetime}
\end{figure}

\clearpage

\begin{figure}
    \centering
    \includegraphics[width=\linewidth]{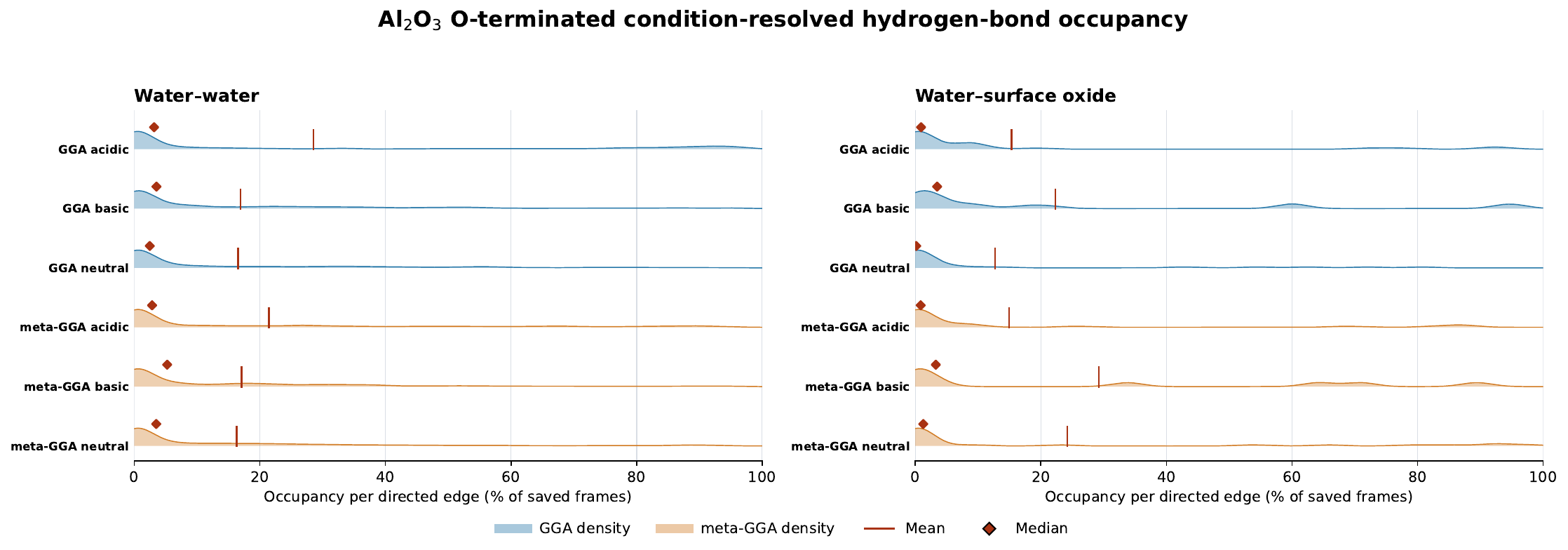}
    \caption{\textbf{Bond occupancy distributions}. Condition-resolved distributions of directed hydrogen-bond edge occupancy for \ce{H2O}-O-terminated-\ce{Al2O3} (0001)  system.}
    \label{fig:H2O_Al2O3_O_term_mp_1143_occupancy}
\end{figure}

\begin{figure}
    \centering
    \includegraphics[width=\linewidth]{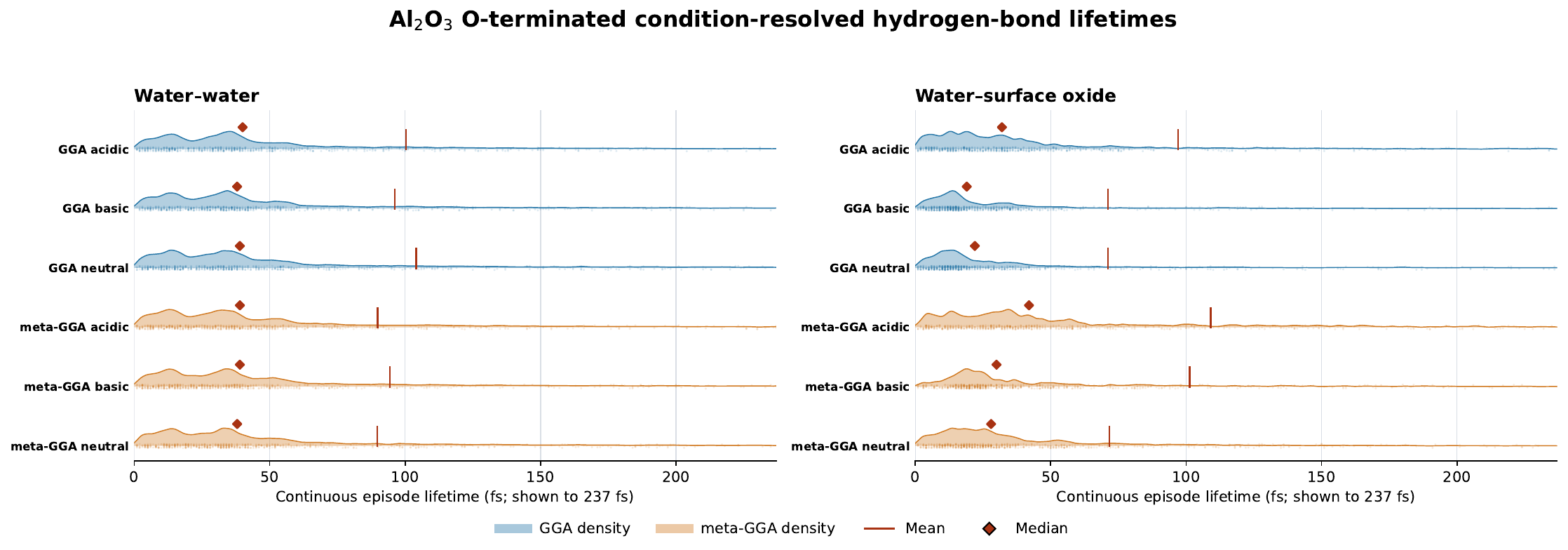}
    \caption{\textbf{Continuous bond lifetimes distributions}. Distributions of continuous hydrogen-bond episode lifetimes for \ce{H2O}-O-terminated-\ce{Al2O3} (0001) system.}
    \label{fig:H2O_Al2O3_O_term_mp_1143_lifetime}
\end{figure}

\end{document}